\documentclass[preprint,10pt]{elsarticle}

\usepackage{amssymb}
\usepackage{amsmath}
\usepackage{hyperref}
\usepackage{subcaption}
\journal{Acta Astronautica}
\usepackage{algorithm}
\usepackage[noend]{algpseudocode}
\usepackage[letterpaper,top=2cm,bottom=2cm,left=3cm,right=3cm,marginparwidth=1.75cm]{geometry}

\usepackage{xcolor}

\begin{document}

\begin{frontmatter}

\title{Space materials spectral BRDF database for RSO photometric analysis}

\author[inst1,inst2]{Luís Filipe Pino Gonçalves} 
\author[inst6,inst7]{Lorenzo Olivieri}
\author[inst6]{Tommaso Troise}
\author[inst6,inst7]{Carlo Bettanini}
\author[inst1,inst3]{Alexandre C. M. Correia}
\author[inst1,inst2]{Bruno Coelho}
\author[inst4]{Domingos Barbosa}
\author[inst1]{Timothée Vaillant}
\author[inst5,inst1]{Allan K. de Almeida Jr}

\affiliation[inst1]{organization = {CFisUC, Departamento de Física, Universidade de Coimbra},
            addressline={Rua Larga 3004}, 
            city={Coimbra},
            postcode={3004-516}, 
            country={Portugal}}
\affiliation[inst2]{organization = {ATLAR Innovation, Ed. Multiusos},
            addressline={Rua Rangel de Lima}, 
            city={Pampilhosa da Serra},
            postcode={3320-229}, 
            country={Portugal}}
\affiliation[inst6]{organization = {CISAS, University of Padova},
            addressline={Via Venezia 1}, 
            city={Padova},
            postcode={35131}, 
            country={Italy}}
\affiliation[inst7]{organization = {DII, University of Padova},
            addressline={Via Venezia 1}, 
            city={Padova},
            postcode={35131}, 
            country={Italy}}
\affiliation[inst3]{organization = {LTE, Observatoire de Paris, Université PSL, Sorbonne Université},
            addressline={77 avenue Denfert-Rochereau}, 
            city={Paris},
            postcode={75014}, 
            country={France}}     
\affiliation[inst4]{organization = {High Performance Computing Chair, University of Évora},
            addressline={R. Romão Ramalho 59}, 
            city={Évora},
            postcode={7000}, 
            country={Portugal}}
\affiliation[inst5]{organization = {Faculty of Sciences and Technology, University of the Azores},
            addressline={Rua da Mãe de Deus}, 
            city={Ponta Delgada},
            postcode={9500-321}, 
            country={Portugal}}

\begin{abstract}
The growing population of artificial objects in Earth orbit has increased the need for reliable space object characterisation techniques. Photometric observations provide cost-effective means of achieving this; however, their interpretation depends strongly on the availability of accurate surface reflectance data. This work introduces a public spectral Bidirectional Reflectance Distribution Function (BRDF) database designed to support photometric analysis of space debris and spacecraft materials, obtained using a public low-cost 3D-printed setup, to facilitate research and collaboration within the space surveillance community for database completion and verification. The resulting database will enable the comparison of observed photometric signatures with reference BRDF data, supporting object classification, material identification, light-curve interpretation, and photometric simulation. 

\end{abstract}

\begin{highlights}
\item Space materials spectral response;
\item BRDF database;
\item Cook Torrance parameters for space materials;
\end{highlights}



\end{frontmatter}

\section{Introduction}

The focus on Space Situational Awareness (SSA) and Space Domain Awareness (SDA) capabilities, in particular the characterisation and identification of Resident Space Objects (RSOs) to maintain accurate catalogues, assess operational risks, and support mitigation strategies for the increasing space debris population, is ever more dependent on photometric data analysis. Temporal variations in the observed brightness, commonly referred to as light curves, contain information about an object’s geometry, rotational state, and surface reflectance properties \cite{MeuPaperAustin}, which can be extracted through accurate models of the interaction between sunlight and materials.  This field of study is also key for computer graphics applications, which has led to a comprehensive list of reflection models, such as the Phong \cite{Phong}, Ashikhmin-Shirley \cite{Ashikhmin-Shirley} or Cook–Torrance \cite{CookTorranceOriginal}, and the creation of Bidirectional Reflectance Distribution Function (BRDF) databases specific for computer graphics applications \cite{BRDF_DataBase1, BRDF_DataBase2, BRDF_DataBase3}. While the reflection models can be used, there is still no comprehensive public BRDF database for space applications such as metallic surfaces, Multi-Layer Insulation (MLI), Carbon-Fibre Reinforced Polymers (CFRP), solar cells, cover glasses, and coatings. There have been works that explore this gap, such as \cite{Cowardin} and \cite{Espetroscopia1}, whose data are stored in the National Aeronautics and Space Administration (NASA) Johnson Space Centre’s Spacecraft Materials Spectral Database and at the Royal Military College of Canada, which are available only to U.S. and Canadian citizens, respectively. \cite{Trailblazer_Data} also contributes to the solution by publishing BRDF spectral measurements of different materials, but with limited resolution (1 point for incidence, and 15$^\circ$/45$^\circ$ for azimuth and azimuth, respectively). \cite{Fankhauser_StarLinks} publishes the BRDF data for a Starlink satellite, which is also vital but requires the participation of further satellite operators for a complete database, and can not be used for other objects. A global public database is then still required to enable analysis and facilitate comparison of the literature and technological advancement across academia. The development of experimentally validated reflectance databases thus represents an important step toward improving the fidelity of photometric models. Spectral data enable both the study of spectral variations with observer and incident positions and the study of albedo filters by integrating the spectral function.

To enable future studies and complement past results, we have created a public spectral BRDF database of common spacecraft materials using a 3D-printed goniometer and a standard fibre-optic spectrometer widely available in universities, making catalogue completion and results verification possible for research groups globally. 
The present measurements assume isotropic surface behaviour and are restricted to the plane of incidence. Possible azimuthal anisotropy was not characterised in the present campaign.
We measured the spectral BRDF for several incident angles ($\theta_i$) between 15$^\circ$ and 75$^\circ$, and observer angles ($\theta_o$) between -90$^\circ$ and 90$^\circ$ in 1$^\circ$ increments.  The spectrometer used and the laboratory-assembled setup are shown in Section 2. The resulting database is intended to provide a starting reference dataset for the SSA community and to support future research in photometric modelling, light-curve inversion, and material classification of unresolved space objects. By making experimentally derived spectral and BRDF properties available, this work contributes to the development of more accurate and physically representative methods for space-object characterisation.

\section{Measuring Setup}

\begin{figure}[h!]
\centering
\begin{minipage}{.4\textwidth}
  \centering
  \includegraphics[height = 45mm]{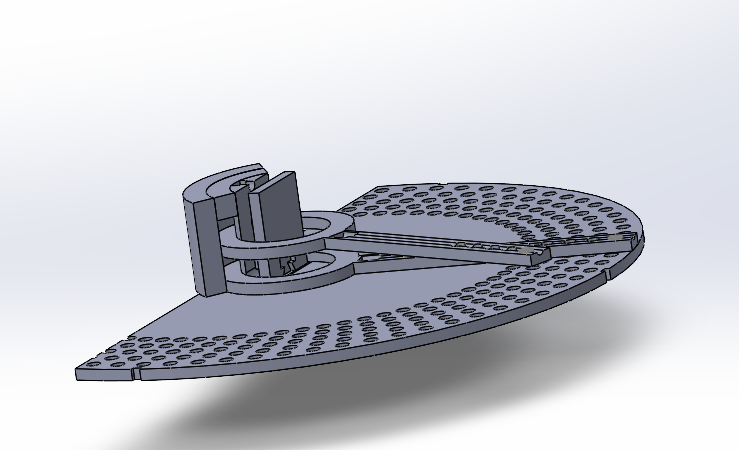}
\end{minipage}%
\begin{minipage}{.6\textwidth}
  \centering
  \includegraphics[height = 45mm]{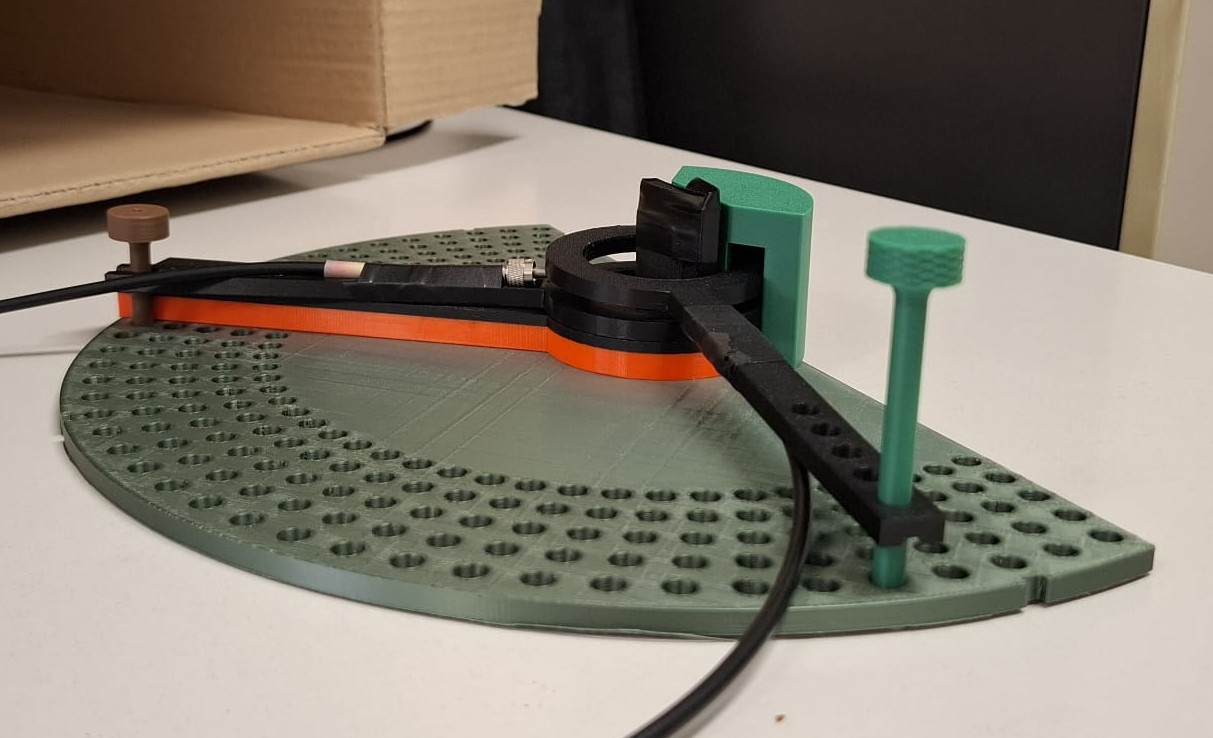}
\end{minipage}
\caption{Model developed (left) and printed implementation (right).} 
\label{fig:SpetrometroMontagem}
\end{figure}

\begin{figure}[h]
\centering
  \includegraphics[height = 30mm]{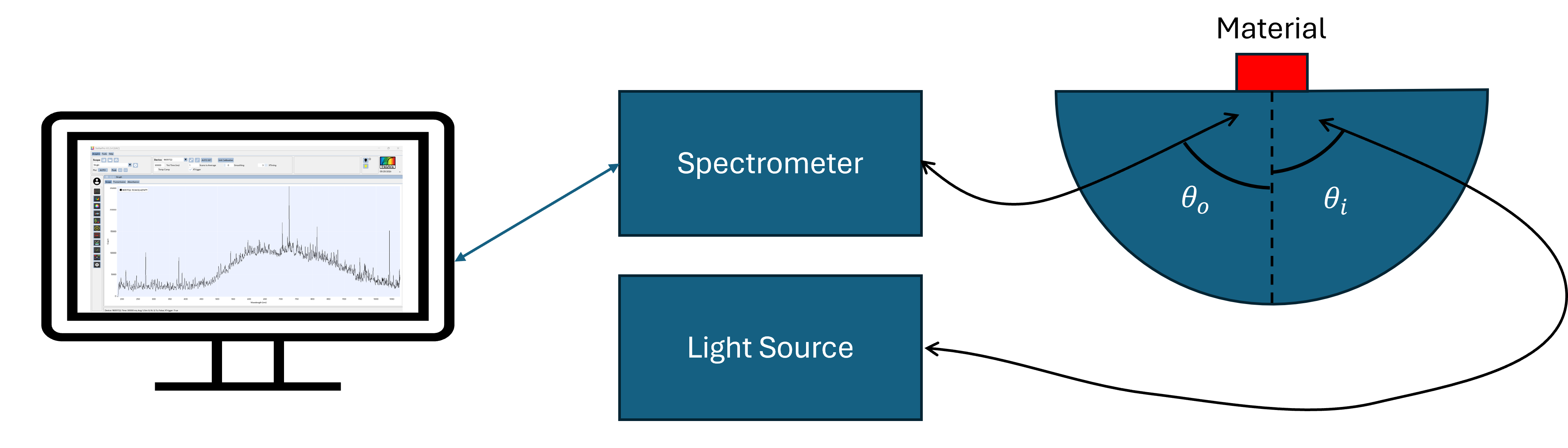}
\caption{Assembly setup for measurement with $\theta_o$ and $\theta_i$ illustrated. The goniometer is covered by a cardboard box to prevent contamination from other light sources, and the measurements were performed with lights turned off.} 
\label{fig:Spetrometro_e_Assembly}
\end{figure}

We constructed a prototype 3D-printed spectrometer goniometer (Figure \ref{fig:SpetrometroMontagem}) to enable its use by other institutions without requiring a large investment, which is a major hindrance for research groups, facilitating result corroboration and database completion. The goniometer is composed of 3 pieces: the base, the centre holder and the optical fibre arms, which are then mounted together. The base is a semi-circular disk with a 15 cm radius, with five rows of 6 mm holes offset by 1$^\circ$ and spaced 5$^\circ$ apart, achieving 1$^\circ$ mechanical precision. However, this is limited by the optical fibre maximum dispersion of 12.7$^\circ$. The centrepiece is mounted in a square hole to eliminate misalignment and comprises a bench vice that enables measuring samples of different thicknesses. The optical fibre arms place the illumination and detector at 20.0 mm from the measured surface. The measuring implementation is shown in Figure \ref{fig:Spetrometro_e_Assembly} using StellarNet’s equipment. The spectrometer used was BLACK-Comet C-SR-50 Spectrometer\footnote{https://www.stellarnet.us/spectrometers/uv-vis-spectrometers/black-comet-sr/} which can measure light in the 220 to 1080 nm range with 2.0 nm resolution, and the light source was SL1 Tungsten Halogen Lamp\footnote{https://www.stellarnet.us/light-sources/visible-light-sources/}, emitting from 350-2500 nm. Each measurement had a unique integration time to maximise counts without saturation, up to a maximum of 20 seconds.

Given the design's simplicity, future models could incorporate improvements. However, these improvements could result in higher model and maintenance costs almost analogous to a full commercial-grade goniometer. Automating the system could enable a faster acquisition rate and higher precision, which could be achieved by inserting stepper motors into the centrepiece or fibre-optic arms. This would require continuous and precise calibration and might require a larger 3D printer if the piece’s size also increases. The second improvement would be to implement fibre-optic collimators, which were not implemented due to unavailability, to address the angle spread associated with the fibre’s numerical aperture. This limits the setup’s effective angular resolution and can broaden the measured specular lobe, or duplicate it for highly specular materials. Because this effect can also be caused by the material’s surface roughness, which is individual to each satellite, we find that it does not invalidate the data.

\section{System Calibration}


In this section, we describe the data correction and calibration process. First, we perform dark correction to correct for detector offset and dark-current contribution by obtaining a dark spectrum ($C_d$) with the input blocked and the same acquisition time as the measurement. This is then subtracted from each measured spectrum ($C_s$) to obtain the corrected output ($C$),
\begin{equation}
    C(\lambda) = C_s(\lambda)-C_d(\lambda).
\end{equation}
Secondly, the flat correction stands for the full setup's response, including calibrating the illumination source radiance. This is achieved by observing a rough white surface and assuming Lambertian reflection \cite{Lambert}. A perfect diffuse Lambertian reflector, with albedo $\rho$, reflects light equally in all directions, having a constant BRDF ($BRDF_{lambertian}$) value across the hemisphere of
\begin{equation}
BRDF_{lambertian}=\frac{\rho}{\pi}.
\end{equation}
We assumed $\rho_{\text {calibrator}}(\lambda) = 0.9$ by using a white sample. The reflected radiance measured at the sensor ($L_r$) is the product of the samples' BRDF with the illumination irradiance ($E_i$):
\begin{equation}
L_r=BRDF \cdot E_i=\frac{\rho}{\pi} E_i.
\end{equation}
This value, in $Wm^{-2}sr^{-1}nm^{-1}$, will be linearly proportional to the dark-corrected count values ($C$) captured on the spectrometer by a constant that we define as $K$. We can determine it by 
\begin{equation}
\begin{aligned}
C &= K \cdot L_r,\\
C_{\text {calibrator }}&=K \cdot \frac{\rho_{\text {calibrator }}}{\pi} \cdot E_i,\\
K&=\frac{C_{\text {calibrator }}}{E_i} \cdot \frac{\pi}{\rho_{\text {calibrator }}}.
\end{aligned}
\end{equation}
This measurement can be done for any $\theta_i$, but it is required to take into account that
\begin{equation}
    E_i = E_0 \cos \theta_i,
\end{equation}
where $E_0$ is the irradiance for $\theta_i = 0$. Additionally, the samples might be taken with a different acquisition time ($t_{sample}$) than the calibrator ($t_{calibrator}$), which leads to the final formula:
\begin{equation}
BRDF(\lambda)=\frac{C_{\text {sample }}(\lambda)}{C_{\text {calibrator }}(\lambda)} \cdot \frac{\rho_{\text {calibrator}}(\lambda)}{\pi} \cdot \frac{\cos \theta_{i,calibrator}}{\cos \theta_{i,sample}} \cdot \frac{t_{calibrator}}{t_{sample}}.
\end{equation}

\begin{figure}[h!]
\centering
\begin{minipage}{.5\textwidth}
  \centering
  \includegraphics[height = 65mm]{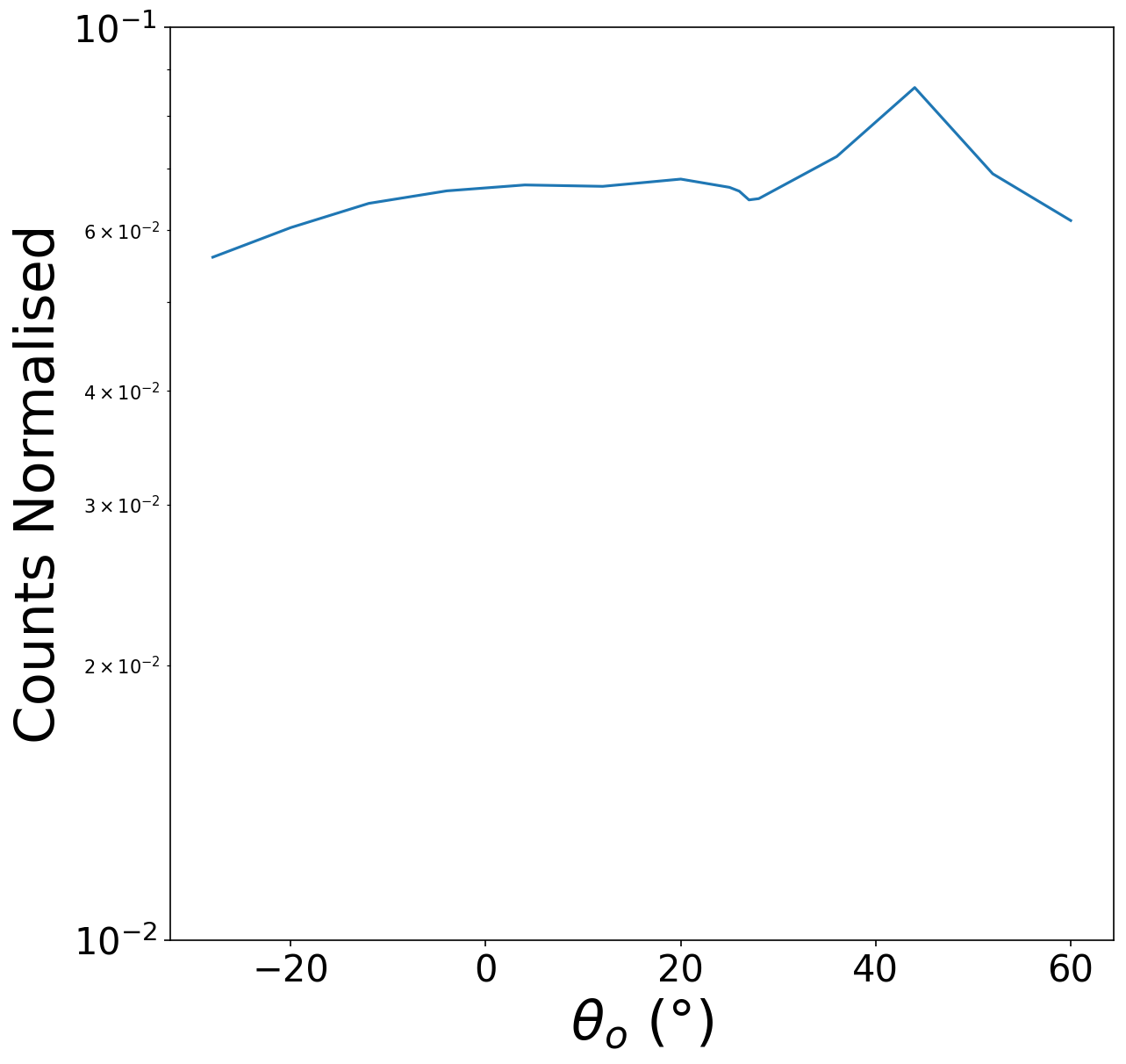}
\end{minipage}%
\begin{minipage}{.5\textwidth}
  \centering
  \includegraphics[height = 65mm]{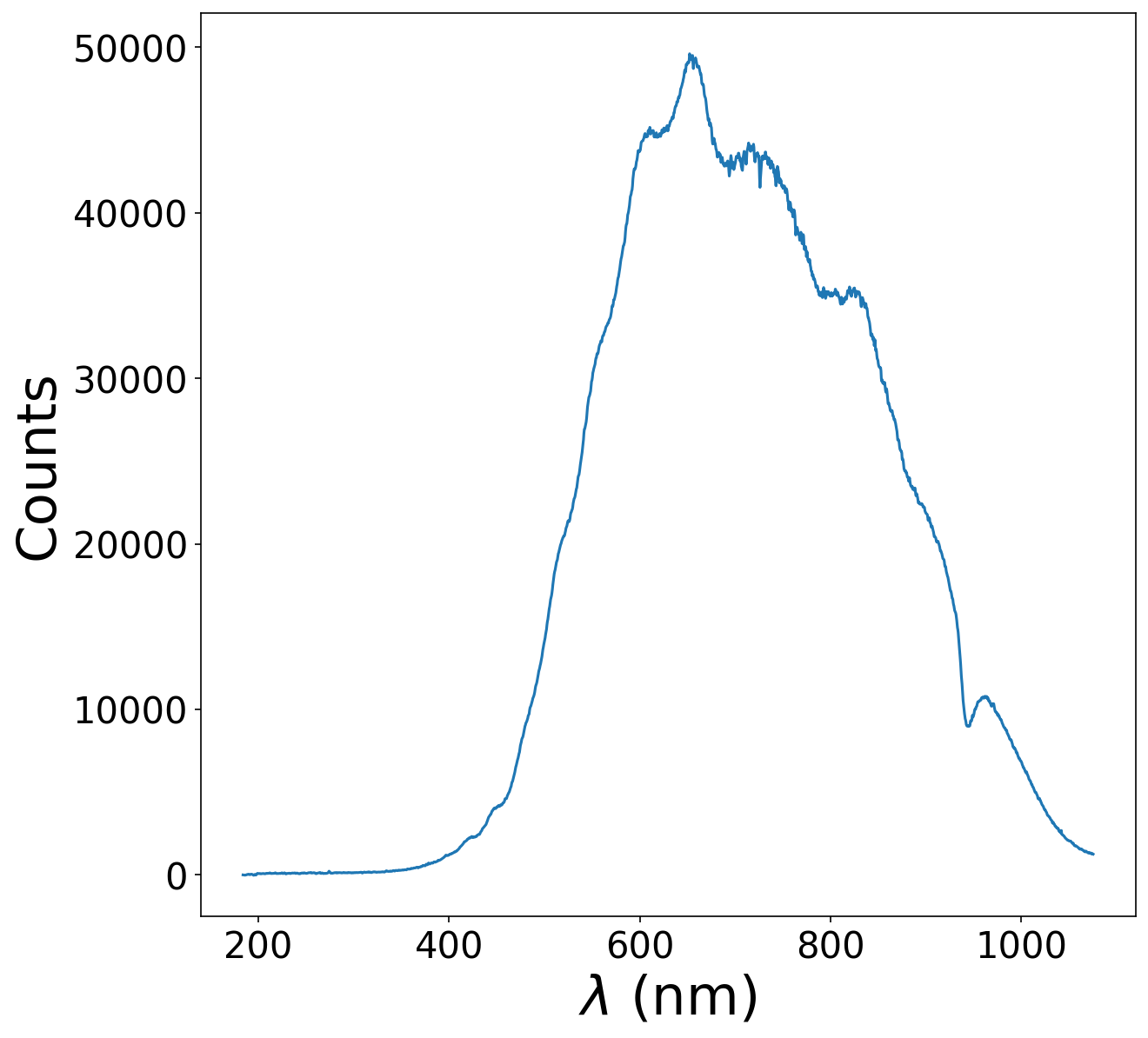}
\end{minipage}
\caption{White sample BRDF measured at a 45$^\circ$ incident angle (left) and calibration spectrum used (right).} 
\label{fig:BRDF_Calibracao}
\end{figure}

To validate the calibrator as a good approximation of a Lambertian object, we measured the response BRDF spectrum for $\theta_i$ = 45$^\circ$, chosen to facilitate laboratory measurement of both the samples' specular and diffuse components to validate the sample as a good approximation of a Lambertian object. The resulting BRDF and calibration spectrum are shown in Figure \ref{fig:BRDF_Calibracao}. Both $\theta_i$ and observation angles ($\theta_o$) are represented in relation to the normal direction, oriented in opposing directions, such that specular reflection is depicted at matching values in the graphs. 

The calibrator's BRDF response shows a specular lobe.  
However, the ratio between the specular peak and the diffuse reflection is $\approx1.6$, significantly smaller than the orders of magnitude difference ($10^2$ to $10^3$) for common materials. This makes the white surface an acceptable approximation for the present measurements \cite{ExemploLambertian1, ExemploLambertian2}. The calibration spectrum approaches zero below approximately 400 nm, which we therefore define as the lower wavelength limit for the analysis. This cutoff excludes approximately 2.5\% of the total integrated area of the B filter. Given the relatively small loss in filter coverage, we consider the remaining data sufficient to provide a reliable approximation.


We determined the albedo filter ratios ($w_f$) as the ratio of the weighted means ($A_f$, $A_{total}$) of the BRDF spectra with and without the respective filter ($T_f$), taking into account the Sun's emission spectrum ($E_{sun}$), respectively. Detector-specific spectral responses were not included to provide instrument-independent reference values. Applications to individual telescopes should account for spectral variations in the sensors' filter.



\begin{equation}
\begin{aligned}
A_f &=
\frac{
\int
BRDF ~E_{sun} T_f\,d\lambda
}{
\int
E_{sun} T_f\,d\lambda
}\\
A_{total} &=
\frac{
\int
BRDF ~E_{sun}\,d\lambda
}{
\int
E_{sun}\,d\lambda
}\\
w_f &= \frac{A_f}{A_{total}}
\end{aligned}
\end{equation}

\begin{figure}[h!]
    \centering
    \includegraphics[width = 0.5\textwidth]{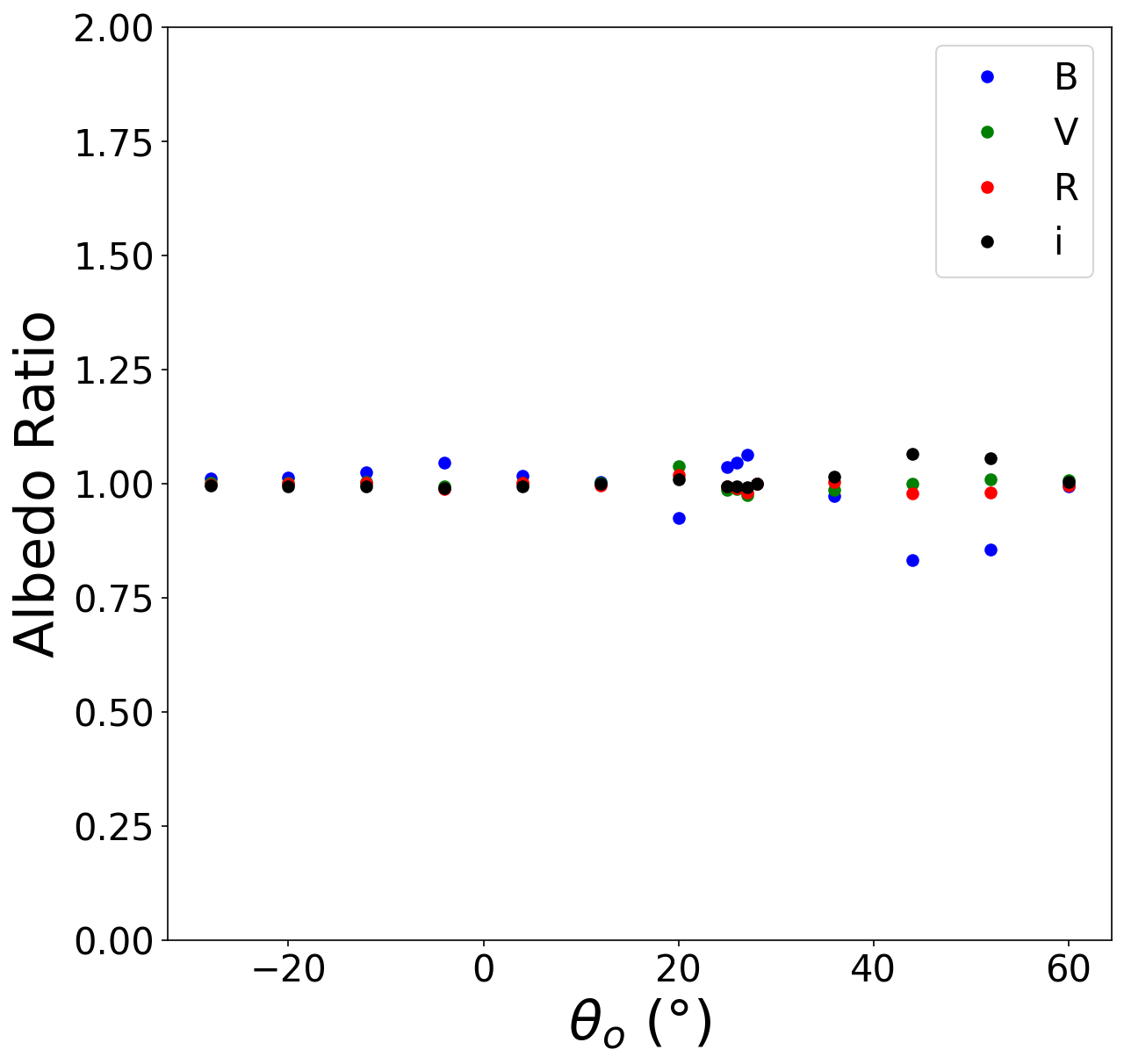}
    \caption{Albedo filter ratio validation with white source calibrator.}
    \label{fig:Colour_Filter_Calibration}
\end{figure}

To validate the method, we applied it to the white sample (Figure \ref{fig:Colour_Filter_Calibration}), obtaining mean values for all filters of (0.994 $\pm$ 0.003), matching the expected value of 1 with 0.6\% error. 


\subsection{Uncertainty Estimation}

The BRDF uncertainty ($\Delta BRDF$) was determined through

\begin{equation}
    \Delta BRDF = \sqrt{\sum_i \Delta m_i^2},
\end{equation}
where $\Delta m_i$ is the error generated by source $i$. We have identified four main sources of error displayed in table \ref{tab:Uncertainty_BRDF} and estimated a combined uncertainty of 10.2\%. The Light source output and spectrometer measuring uncertainty was taken from the equipment datasheet; the dark current error was determined through the ratio of a dark’s standard deviation to the peak of CFRP’s diffuse reflection, which had the lowest signal and the calibrator uncertainty was determined compared with the lowest possible albedo for a white sample of 0.8 \cite{Kubelka2004onOO}. Measurement repeatability was not independently characterised in the present campaign and will be assessed through repeated measurements in future database acquisitions

\begin{table}[h]
\centering
\caption{Sources of uncertainty for BRDF value measurement.}
\label{tab:Uncertainty_BRDF}
\begin{tabular}{cc}
\hline
Uncertainty Source & Value (\%) \\ \hline
Light Source       & 0.2        \\ \hline
Spectrometer       & 0.2        \\ \hline
Dark Current       & 2          \\ \hline
Calibrator         & 10         \\ \hline
\end{tabular}
\end{table}

\section{Measured Materials}

\begin{figure}[h!]
    \centering
    \begin{subfigure}[b]{0.365\textwidth}
       \centering
       \includegraphics[width=\textwidth]{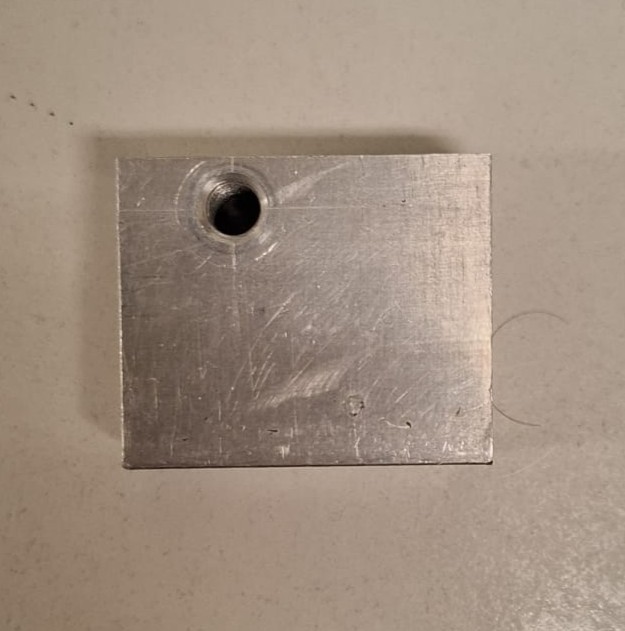} 
    \end{subfigure}
    \hfill
    \begin{subfigure}[b]{0.365\textwidth}  
        \centering 
        \includegraphics[width=\textwidth]{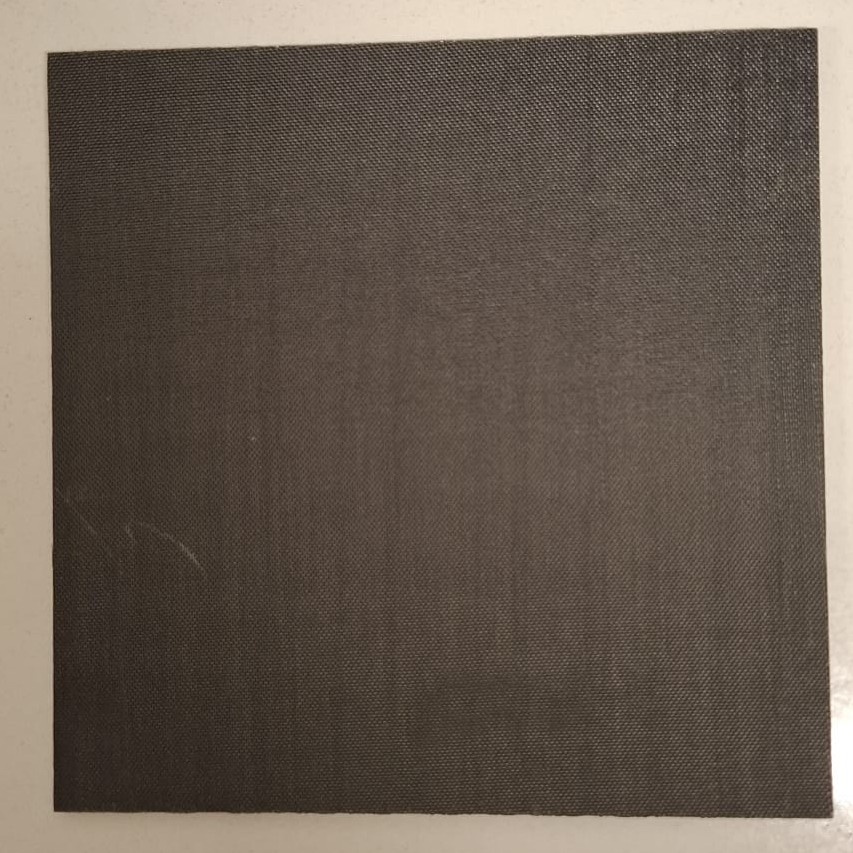}
    \end{subfigure}
    \vskip\baselineskip
     \begin{subfigure}[b]{0.365\textwidth}   
        \centering 
        \includegraphics[width=\textwidth]{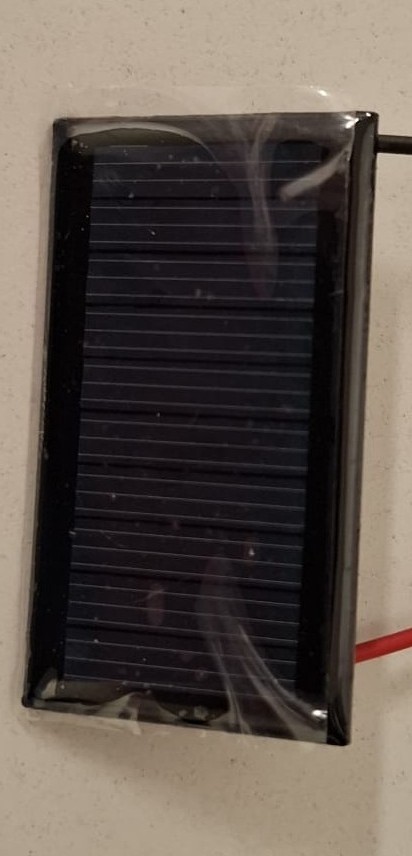}
    \end{subfigure}
    \hfill
    \begin{subfigure}[b]{0.365\textwidth}   
        \centering 
        \includegraphics[width=\textwidth]{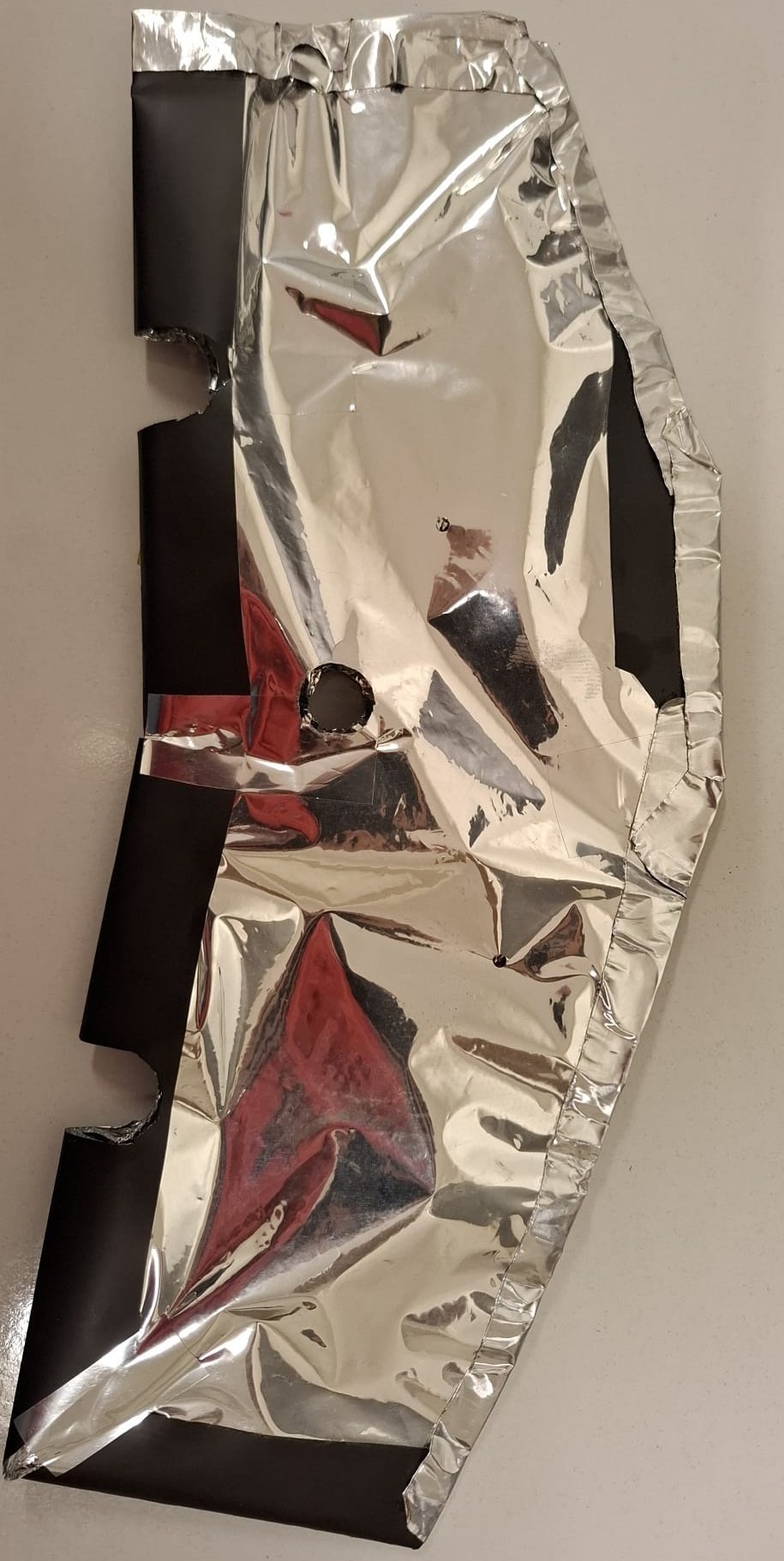}
    \end{subfigure}
    \caption{Sample materials used: aluminium (top-left), CFRP (top-right), solar-cell (bottom-left) and MLI (bottom-right).}
    \label{fig:Samples_Measured}
\end{figure}

We have measured samples of aluminium, alluminium-colored MLI, Carbon Fibre Reinforced Polymers (CFRP), a solar cell (Figure \ref{fig:Samples_Measured}) and the solar cell with a protective glass cover. The samples were remnants from models for a CubeSat constructed in Padova (AlbaSat) \cite{AlbaSat}, or hypervelocity shooting targets \cite{PaperFrancesco}, ensuring that the materials approximate what is used in spacecraft.
Table \ref{tab:Material_Properties_Espetrometro} summarises the material properties identified for each substance according to the Cook-Torrance parameters. This reflection model is controlled by 3 parameters: the diffuse albedo ($w$), the diffuse coefficient ($d$) and the surface roughness ($m$) and is mathematically described by
\begin{equation}
BRDF= d R_d+(1-d) R_s ,
\label{eq:contribuicaoCookTorrance}
\end{equation}

\noindent where $R_d$ and $R_s$ are the diffuse and specular reflectances, respectively, given by: 

\begin{equation}
\begin{aligned}
R_d&=w / \pi, \\
R_s&=\frac{D G F}{4\left(\mathbf{n} \cdot \mathbf{l}\right)\left(\mathbf{n} \cdot \mathbf{v}\right)}.
\label{eq:CookTorranceEspecular}
\end{aligned}
\end{equation}
where $\mathbf{v}$, $\mathbf{l}$, are the observing and illumination direction, respectively, and $\mathbf{n}$ the facet normal vector. In turn, to calculate $R_s$ three contributions need to be computed: the facet slope distribution function ($D$), the geometrical attenuation factor ($G$), and the Fresnel reflection model ($F$), which can be obtained from: 

\begin{equation}
\begin{aligned}
D&=\frac{1}{\pi m^2 \cos ^4 \alpha} e^{-[\tan \alpha / m]^2},\\
G&=\min \left\{1, \frac{2\left(\mathbf{n} \cdot \mathbf{h}\right)\left(\mathbf{n} \cdot \mathbf{v}\right)}{\mathbf{v} \cdot \mathbf{h}}, \frac{2\left(\mathbf{n} \cdot \mathbf{h}\right)\left(\mathbf{n} \cdot \mathbf{l}\right)}{\mathbf{v} \cdot \mathbf{h}}\right\},\\
F&=\frac{(g-c)^2}{2(g+c)^2}\left\{1+\frac{[c(g+c)-1]^2}{[c(g-c)+1]^2}\right\},
\label{eq:CookTorranceF}
\end{aligned}
\end{equation}

\noindent with 

\begin{equation}
\begin{aligned}
\alpha&=\arccos(\mathbf{h} \cdot \mathbf{n}),\\
c&=\cos (\theta)=\mathbf{v} \cdot \mathbf{h},\\
g^2&=n^2+c^2-1,\\
n&=\frac{1+\sqrt{w}}{1-\sqrt{w}}.
\end{aligned}
\end{equation}

\begin{figure}[h!]
    \centering
    \begin{subfigure}[b]{0.48\textwidth}
        \centering
        \includegraphics[height=60mm]{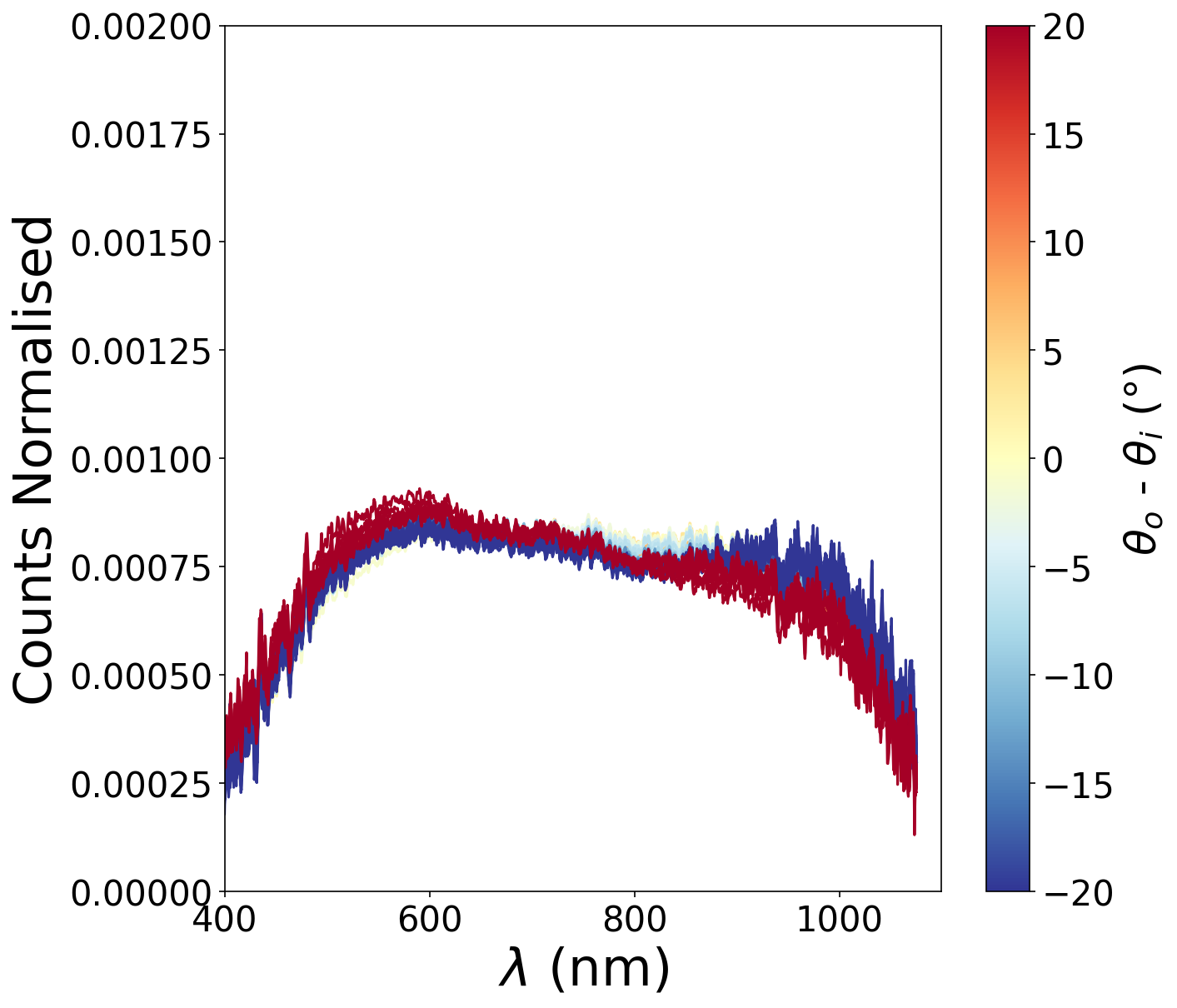}
        \caption{Spectral data with constant $\theta_i$.}
    \end{subfigure}
    \hfill
    \begin{subfigure}[b]{0.48\textwidth}
        \centering
        \includegraphics[height=60mm]{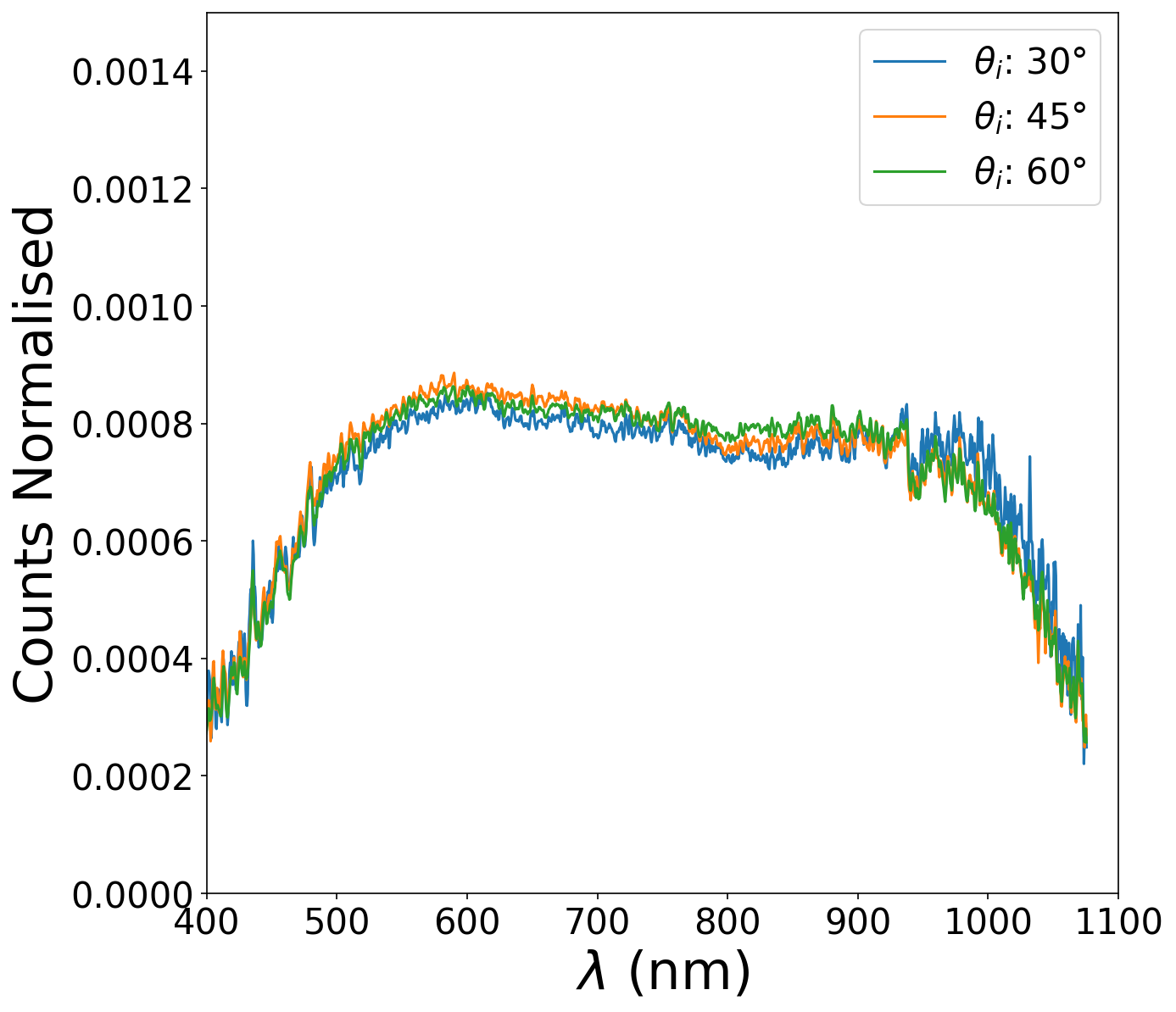}
        \caption{Spectral data with constant $\theta_o$.}
    \end{subfigure}
    \vspace{0.5cm}
    \begin{subfigure}[b]{0.9\textwidth}
        \centering
        \includegraphics[width=\textwidth]{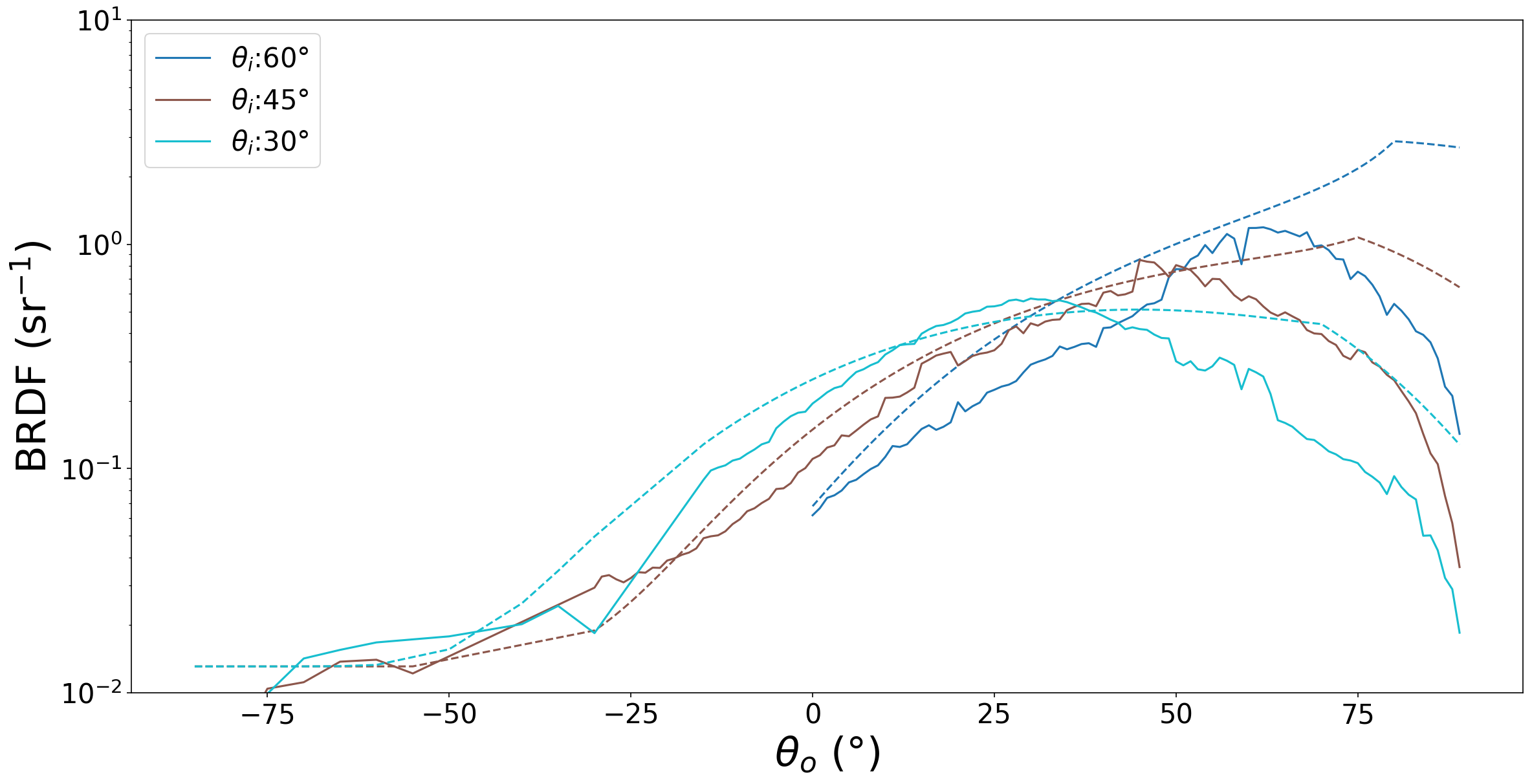}
        \caption{BRDF fit with RMSE = 0.043.}
    \end{subfigure}
    \\ \vspace{-0.5cm}
    \begin{subfigure}[b]{0.4\textwidth}
        \centering
        \includegraphics[width=\textwidth]{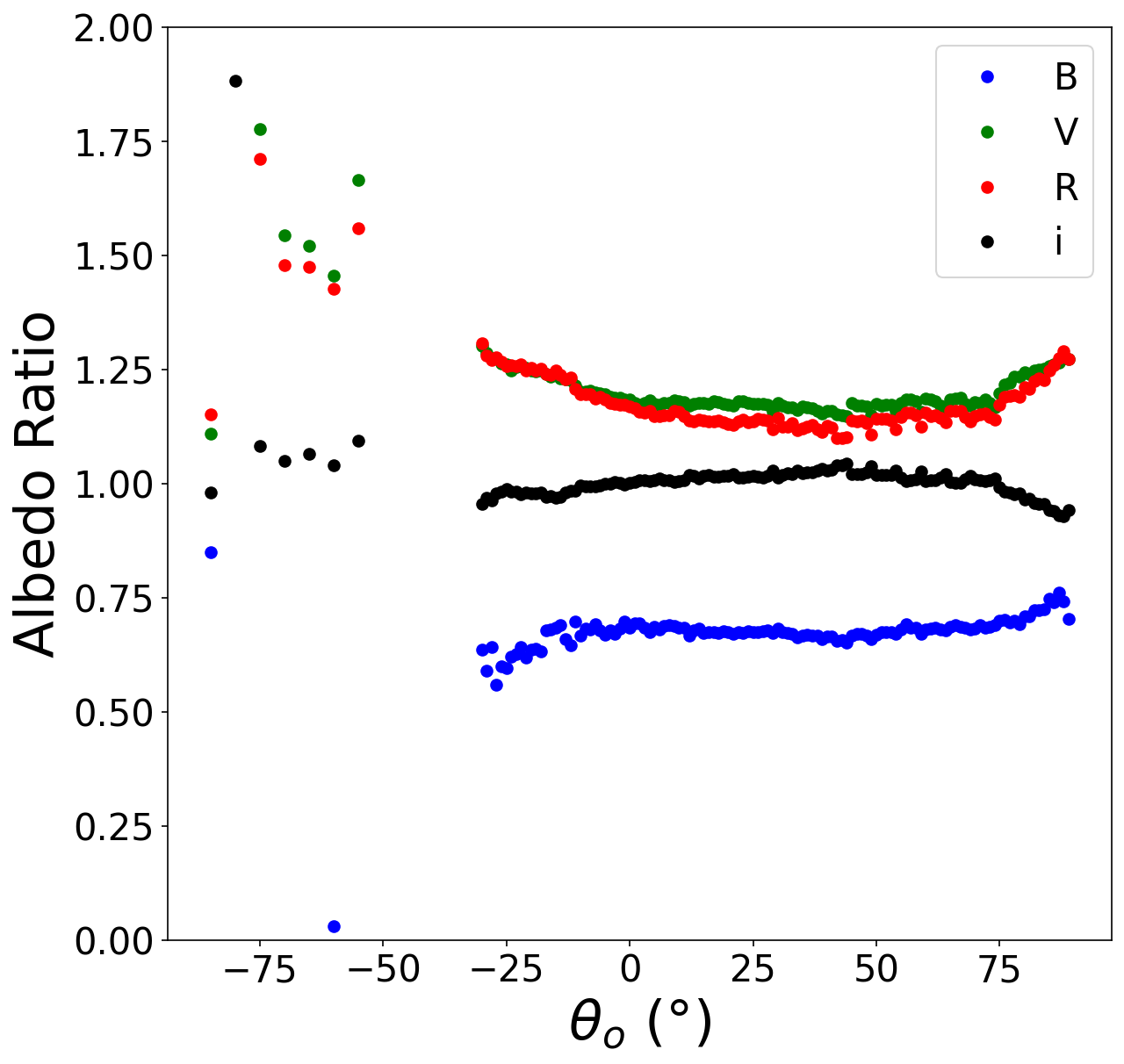}
        \caption{Albedo filter ratio determination with $\theta_i =$ 45$^\circ$.}
    \end{subfigure}
    \caption{Experimental results for the aluminium sample. (a) Spectral data for varying $\theta_o$ and $\theta_i$ = $30^\circ$. (b) Spectral data for $\theta_o$ = $62^\circ$ and varying $\theta_i$. (c) BRDF fit comparing measured (solid) and simulated (dashed) data. (d) Albedo filter ratio determination.}
    \label{fig:Aluminium_Results}
\end{figure}

These were determined through minimising the Root Mean Squared Error (RMSE) between simulated and real data in log scale using a simulated annealing optimiser \cite{MeuPaperAustin}.  We display four plots for each material: the spectrum for varying $\theta_i$, the spectrum with varying $\theta_o$, BRDF fits, and albedo filter ratios determination (Figures \ref{fig:Aluminium_Results} to \ref{fig:SolarCell_Cover_Results}). The first two plots are displayed in normalised counts (such that their sum equals 1) rather than BRDF units to facilitate direct comparison across all cases, since the specular reflection would be on a significantly different scale and the variations would not be visible on the graph. To avoid visual clutter, only the data for incident angles of 30$^\circ$, 45$^\circ$, and 60$^\circ$ are plotted, with the number of points shown in Table \ref{tab:Numero_Dados_Obtidos}.

\begin{table}[h]
\centering
\caption{Best fit material properties for each material analysed using the spectra acquired. $w$ quantifies the albedo, $d$ the percentage of diffuse reflectance, $m$ the surface roughness of the Cook-Torrance parameters, and $w_X$ the albedo ratio for filter X. RMSE of fit from Cook Torrance model to BRDF measurements.}
\label{tab:Material_Properties_Espetrometro}
\begin{tabular}{cccccccc|c}
\hline
           & $w$  & $d$  & $m$  &$w_B$ & $w_V$ & $w_R$ & $w_i$ & RMSE\\ \hline
Aluminium  & 0.510  & 0.081  & 0.334  & 0.637  & 1.136  & 1.084 & 1.010 & 0.043 \\ \hline
MLI        & 0.185  & 0.307  & 0.067  & 1.182  & 0.914  & 1.102 & 0.833 & 0.291 \\ \hline
CFRP       & 0.099 & 0.966 & 0.189 & 0.620  & 1.17  & 1.021 & 1.090 & 0.034 \\ \hline
Solar Cell & 0.014  & 0.652  & 0.079  & 1.002  & 0.983  & 1.150 & 0.928 & 0.125 \\ \hline
Solar Cell with Cover & 0.074 & 0.412  & 0.059  & 0.806  & 1.113  & 1.132 & 0.964 & 0.093 \\ \hline
\end{tabular}
\end{table}

\begin{table}[h]
\centering
\caption{Number of points taken for each material for $\theta_i$=30$^\circ$, 45$^\circ$, 60$^\circ$.}
\label{tab:Numero_Dados_Obtidos}
\begin{tabular}{cccc}
\hline
           & $\theta_i$ = 30$^\circ$  & $\theta_i$ = 45$^\circ$  & $\theta_i$ = 60$^\circ$  \\ \hline
Aluminium  & 115 & 127 & 90 \\ \hline
CFRP        & 80 & 91 & 93 \\ \hline
MLI & 54 & 63 & 57 \\ \hline
Solar Cell  & 85 & 53 & 62  \\ \hline
Solar Cell with Cover  & 70 & 65 & 81  \\ \hline
\end{tabular}
\end{table}

\clearpage

\subsection{Aluminium}

\clearpage

\subsection{MLI}

\begin{figure}[h!]
    \centering
    \begin{subfigure}[b]{0.48\textwidth}
        \centering
        \includegraphics[height=60mm]{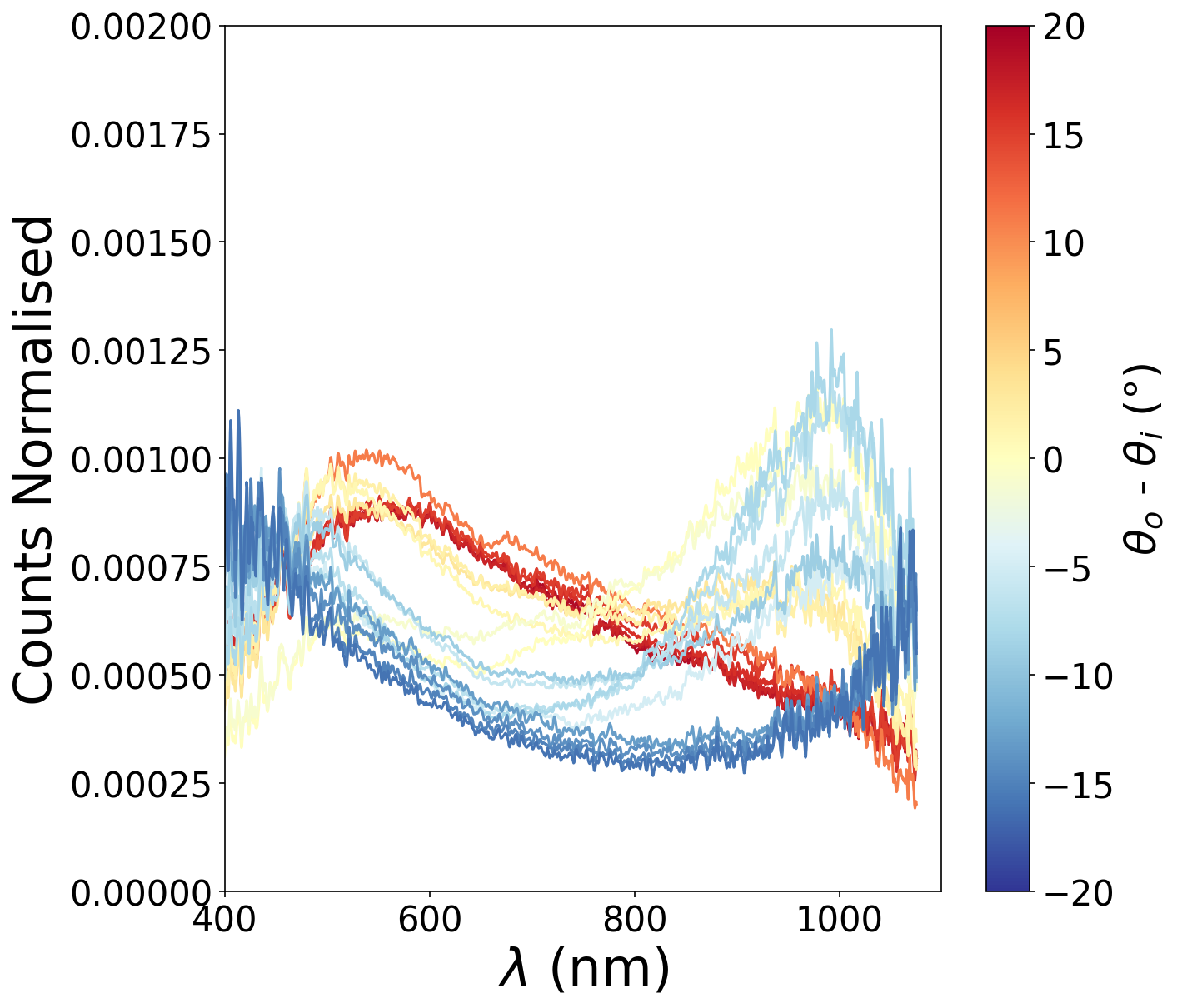}
        \caption{Spectral data with constant $\theta_i$.}
    \end{subfigure}
    \hfill
    \begin{subfigure}[b]{0.48\textwidth}
        \centering
        \includegraphics[height=60mm]{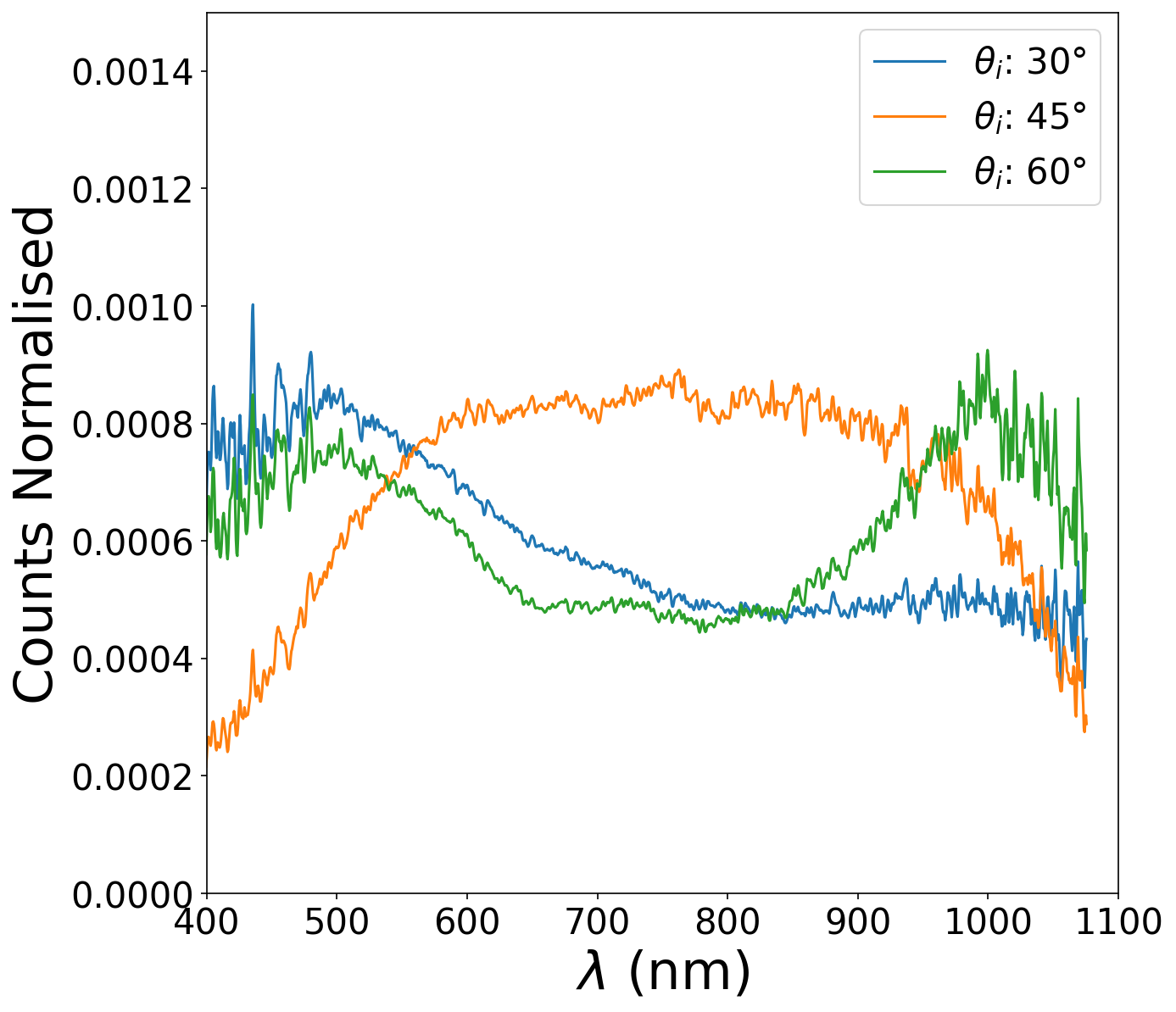}
        \caption{Spectral data with constant $\theta_o$.}
    \end{subfigure}
    \vspace{0.5cm}
    \begin{subfigure}[b]{0.9\textwidth}
        \centering
        \includegraphics[width=\textwidth]{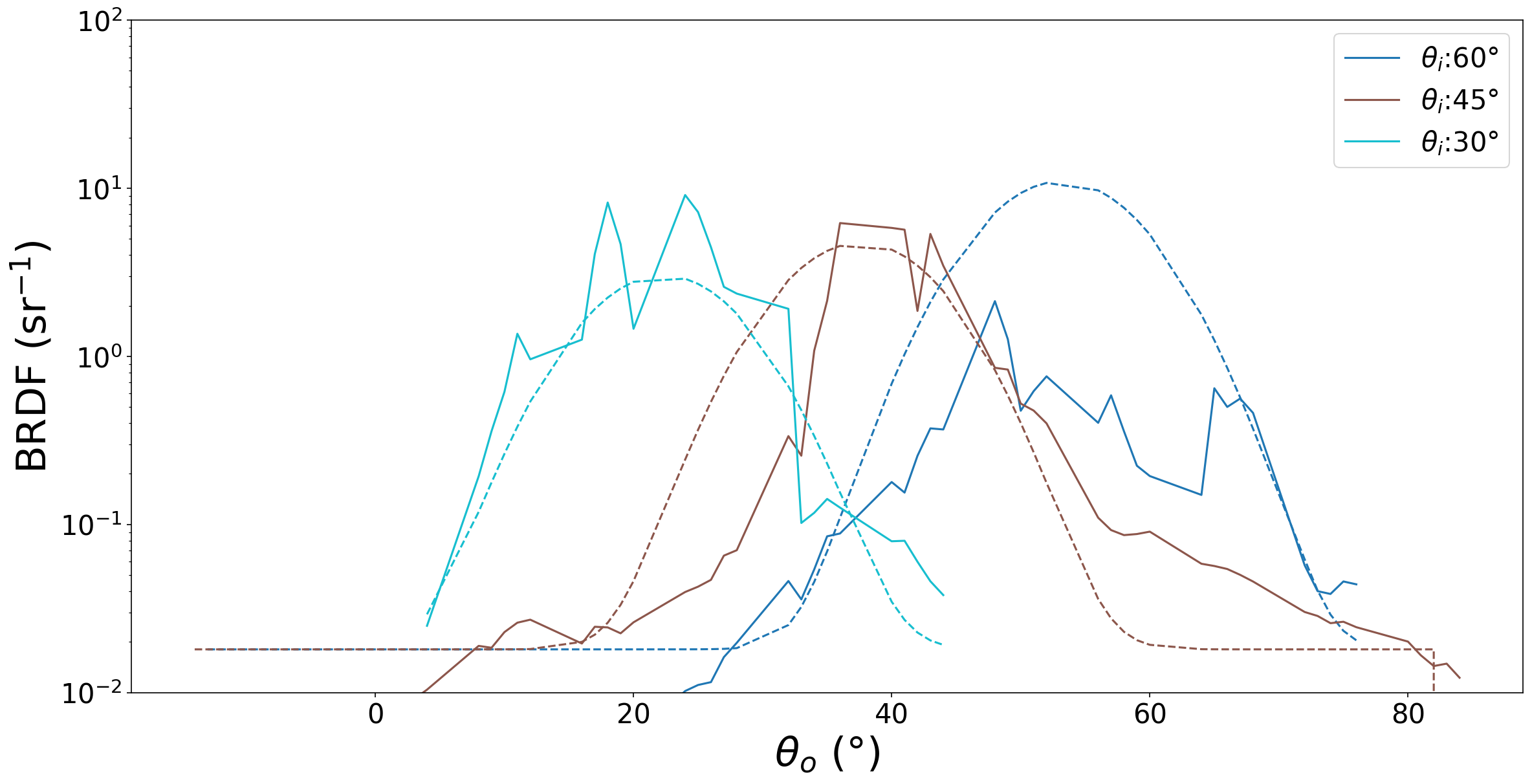}
        \caption{BRDF fit with RMSE = 0.291.}
    \end{subfigure}
    \\ \vspace{-0.5cm}
    \begin{subfigure}[b]{0.4\textwidth}
        \centering
        \includegraphics[width=\textwidth]{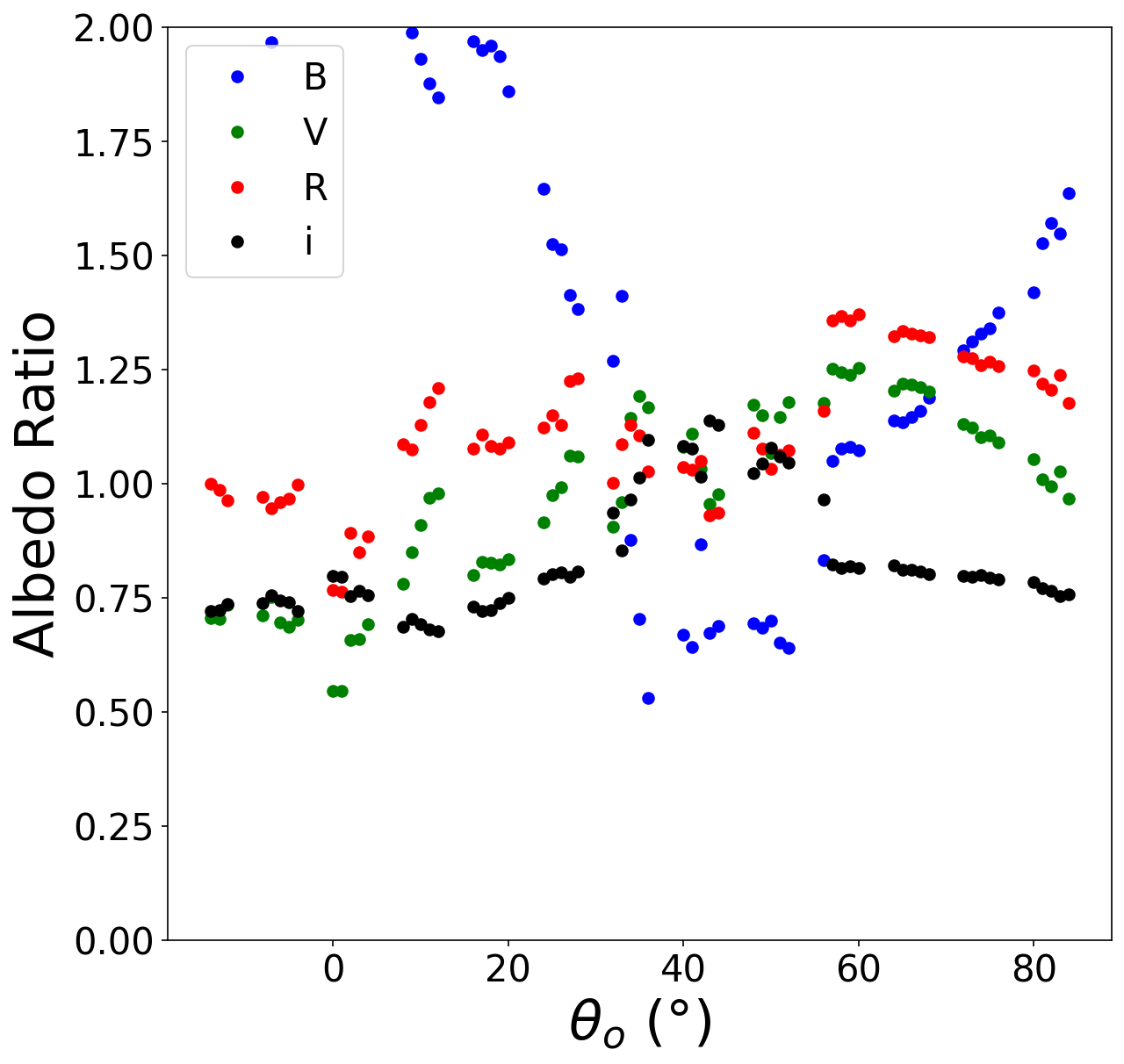}
        \caption{Albedo filter ratio determination with $\theta_i =$ 45$^\circ$.}
    \end{subfigure}
    \caption{Experimental results for the MLI sample. (a) Spectral data for varying $\theta_o$ and $\theta_i$ = $30^\circ$. (b) Spectral data for $\theta_o$ = $62^\circ$ and varying $\theta_i$. (c) BRDF fit comparing measured (solid) and simulated (dashed) data. (d) Albedo filter ratio determination.}
    \label{fig:MLI_Results}
\end{figure}

\clearpage

\subsection{CFRP}
\begin{figure}[h!]
    \centering
    \begin{subfigure}[b]{0.48\textwidth}
        \centering
        \includegraphics[height=60mm]{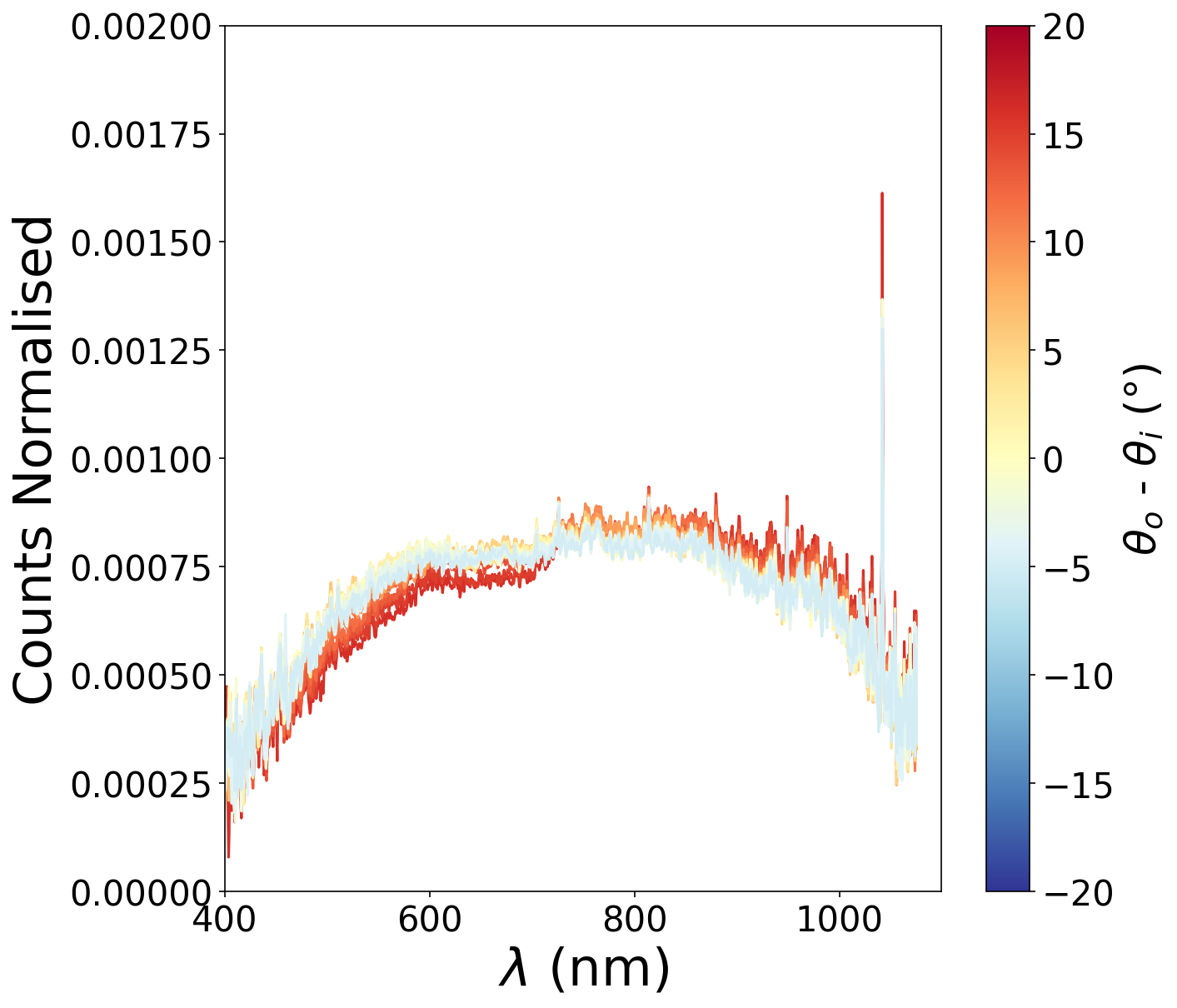}
        \caption{Spectral data with constant $\theta_i$.}
    \end{subfigure}
    \hfill
    \begin{subfigure}[b]{0.48\textwidth}
        \centering
        \includegraphics[height=60mm]{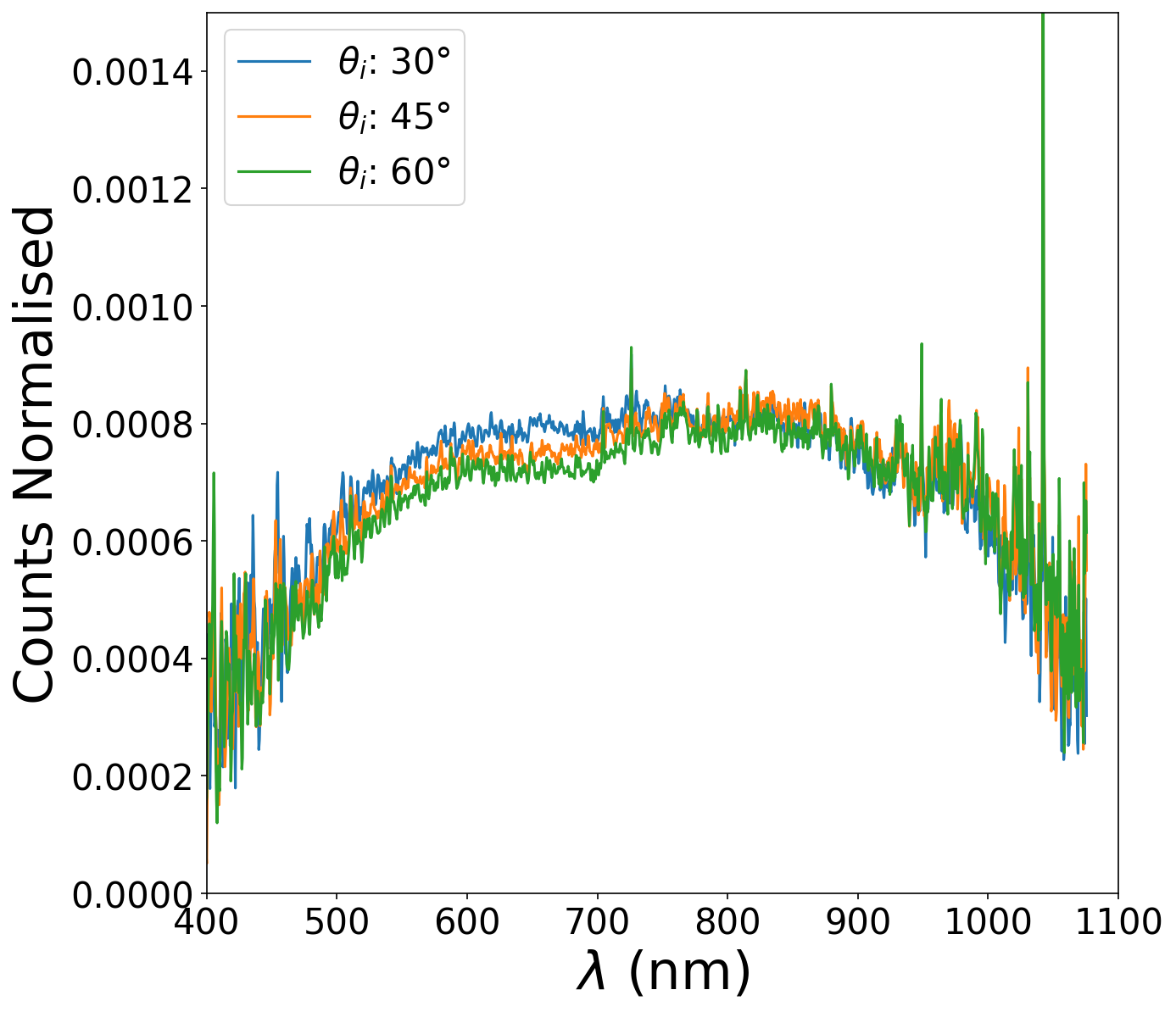}
        \caption{Spectral data with constant $\theta_o$.}
    \end{subfigure}
    \vspace{0.5cm}
    \begin{subfigure}[b]{0.9\textwidth}
        \centering
        \includegraphics[width=\textwidth]{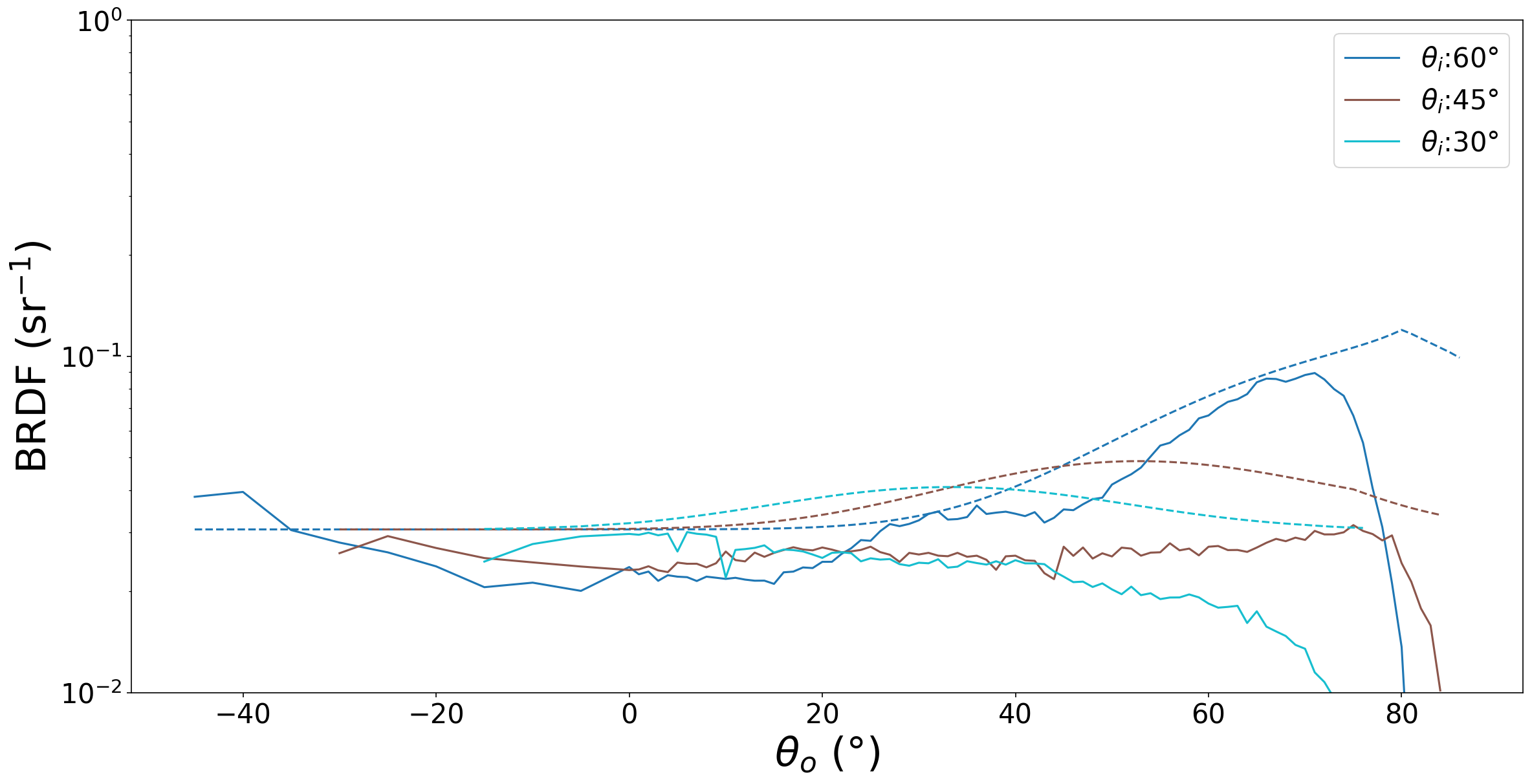}
        \caption{BRDF fit with RMSE = 0.034.}
    \end{subfigure}
    \\ \vspace{-0.5cm}
    \begin{subfigure}[b]{0.4\textwidth}
        \centering
        \includegraphics[width=\textwidth]{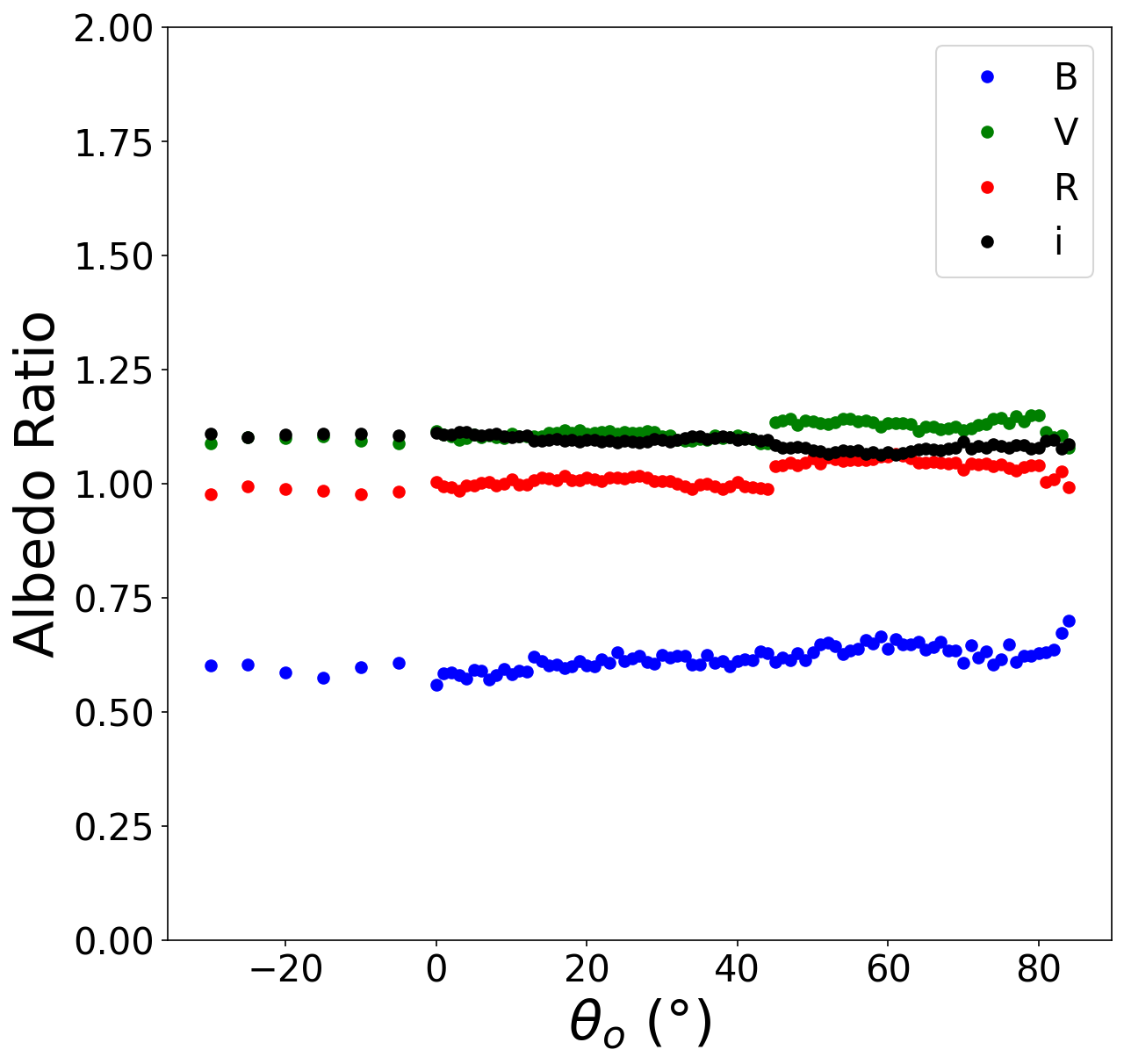}
        \caption{Albedo filter ratio determination with $\theta_i =$ 45$^\circ$.}
    \end{subfigure}
    \caption{Experimental results for the CFRP sample. (a) Spectral data for varying $\theta_o$ and $\theta_i$ = $30^\circ$. (b) Spectral data for constant $\theta_o$ = $62^\circ$ and varying $\theta_i$. (c) BRDF fit comparing measured (solid) and simulated (dashed) data. (d) Albedo filter ratio determination.}
    \label{fig:CFRP_Results}
\end{figure}

\clearpage

\subsection{Solar Cell}

\begin{figure}[h!]
    \centering
    \begin{subfigure}[b]{0.48\textwidth}
        \centering
        \includegraphics[height=60mm]{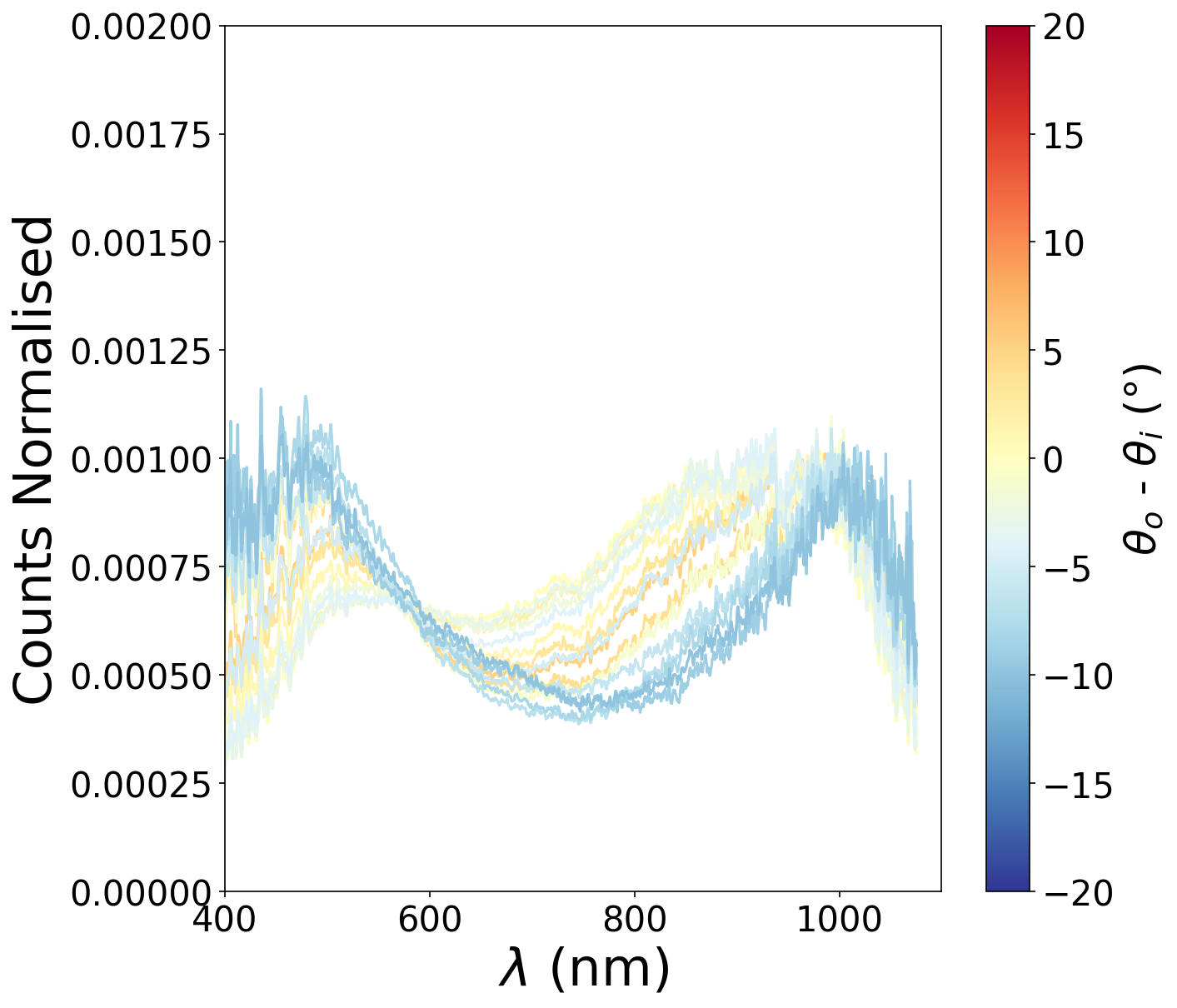}
        \caption{Spectral data with constant $\theta_i$.}
    \end{subfigure}
    \hfill
    \begin{subfigure}[b]{0.48\textwidth}
        \centering
        \includegraphics[height=60mm]{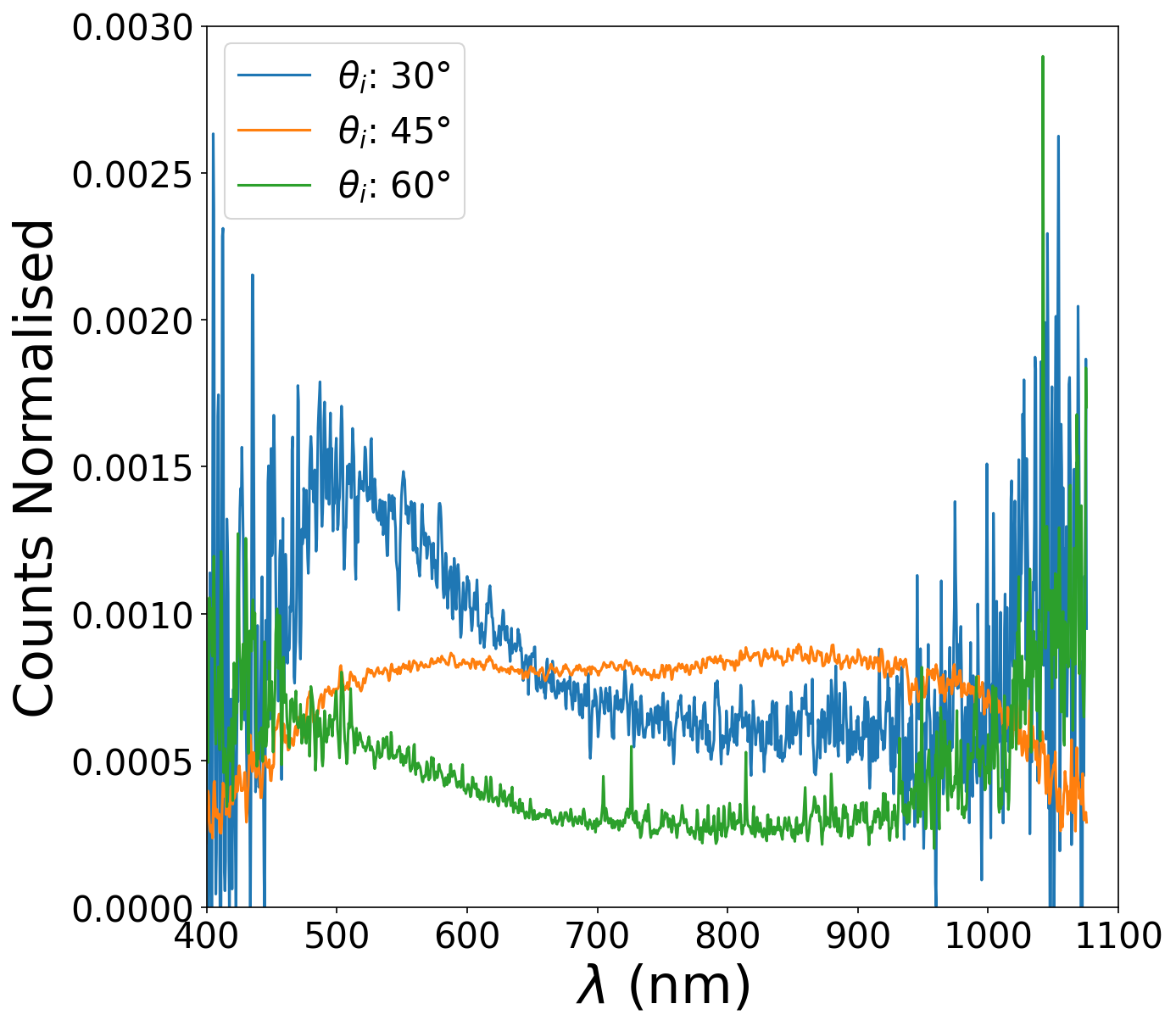}
        \caption{Spectral data with constant $\theta_o$.}
    \end{subfigure}
    \vspace{0.5cm}
    \begin{subfigure}[b]{0.9\textwidth}
        \centering
        \includegraphics[width=\textwidth]{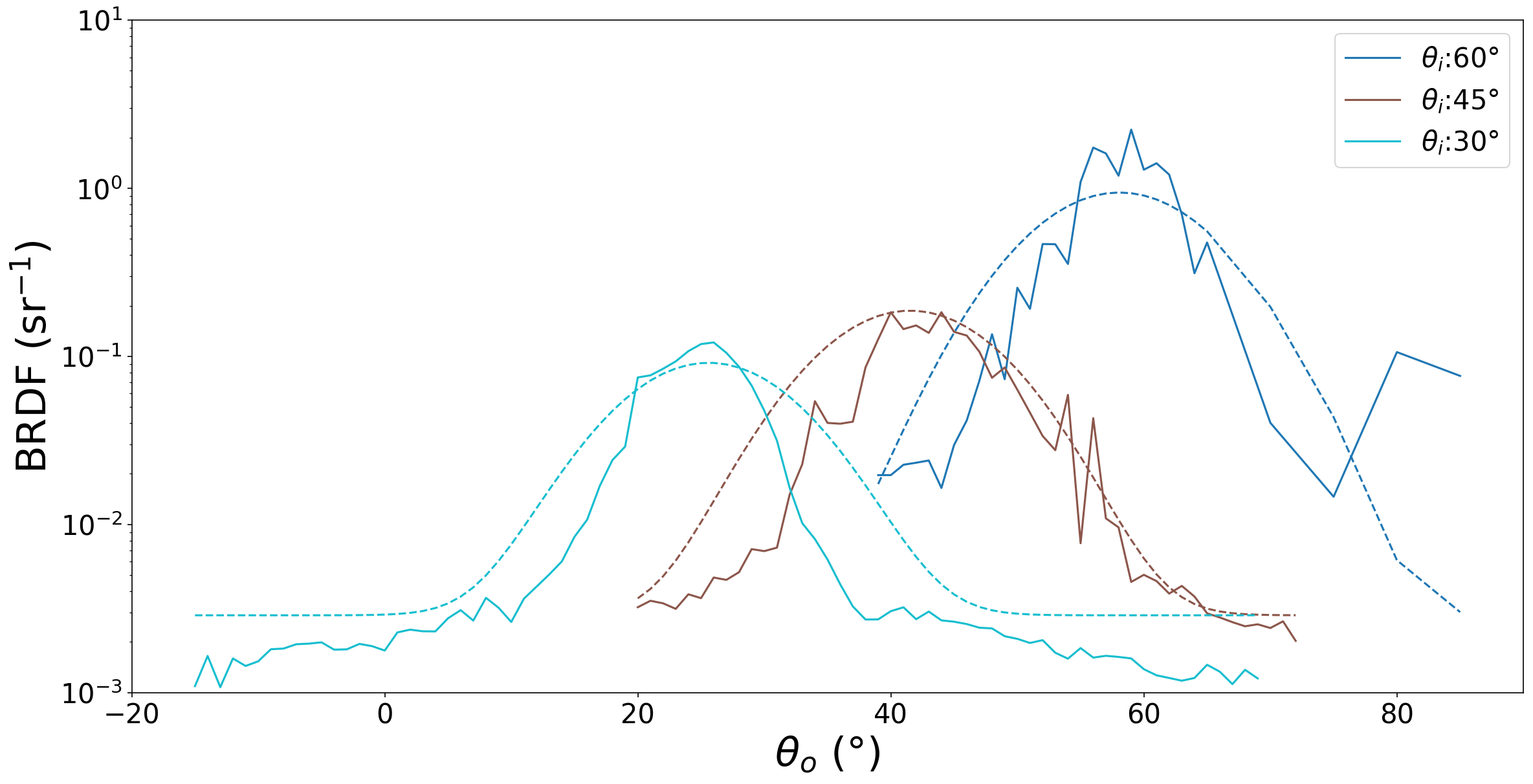}
        \caption{BRDF fit with RMSE = 0.125.}
    \end{subfigure}
    \\ \vspace{-0.5cm}
    \begin{subfigure}[b]{0.4\textwidth}
        \centering
        \includegraphics[width=\textwidth]{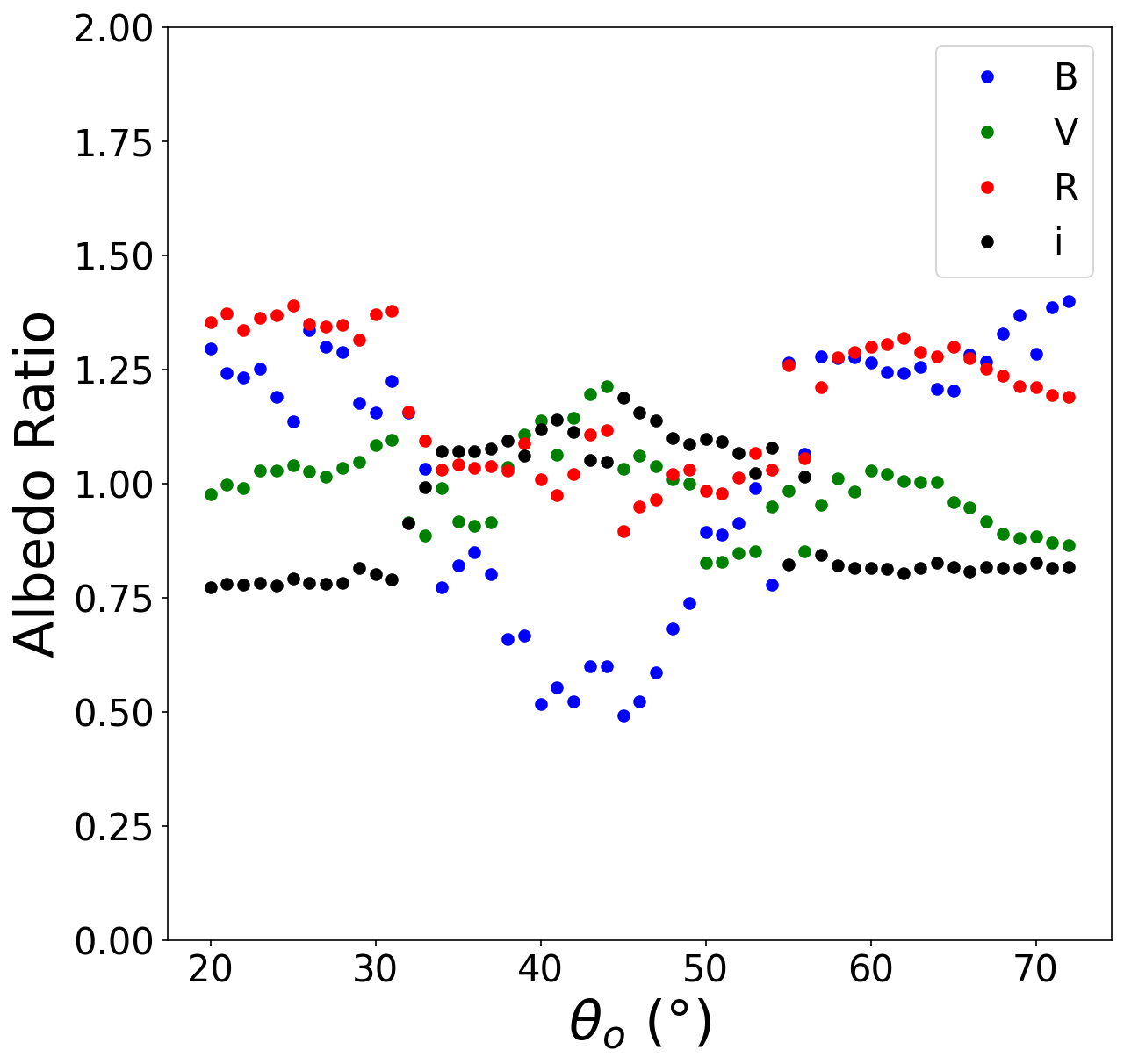}
        \caption{Albedo filter ratio determination with $\theta_i =$ 45$^\circ$.}
    \end{subfigure}
    \caption{Experimental results for the Solar Cell sample. (a) Spectral data for varying $\theta_o$ and $\theta_i$ = $30^\circ$. (b) Spectral data for $\theta_o$ = $62^\circ$ and varying $\theta_i$. (c) BRDF fit comparing measured (solid) and simulated (dashed) data. (d) Albedo filter ratio determination.}
    \label{fig:SolarCell_Results}
\end{figure}

\clearpage

\subsection{Solar Cell with Cover}
\begin{figure}[h!]
    \centering
    \begin{subfigure}[b]{0.48\textwidth}
        \centering
        \includegraphics[height=60mm]{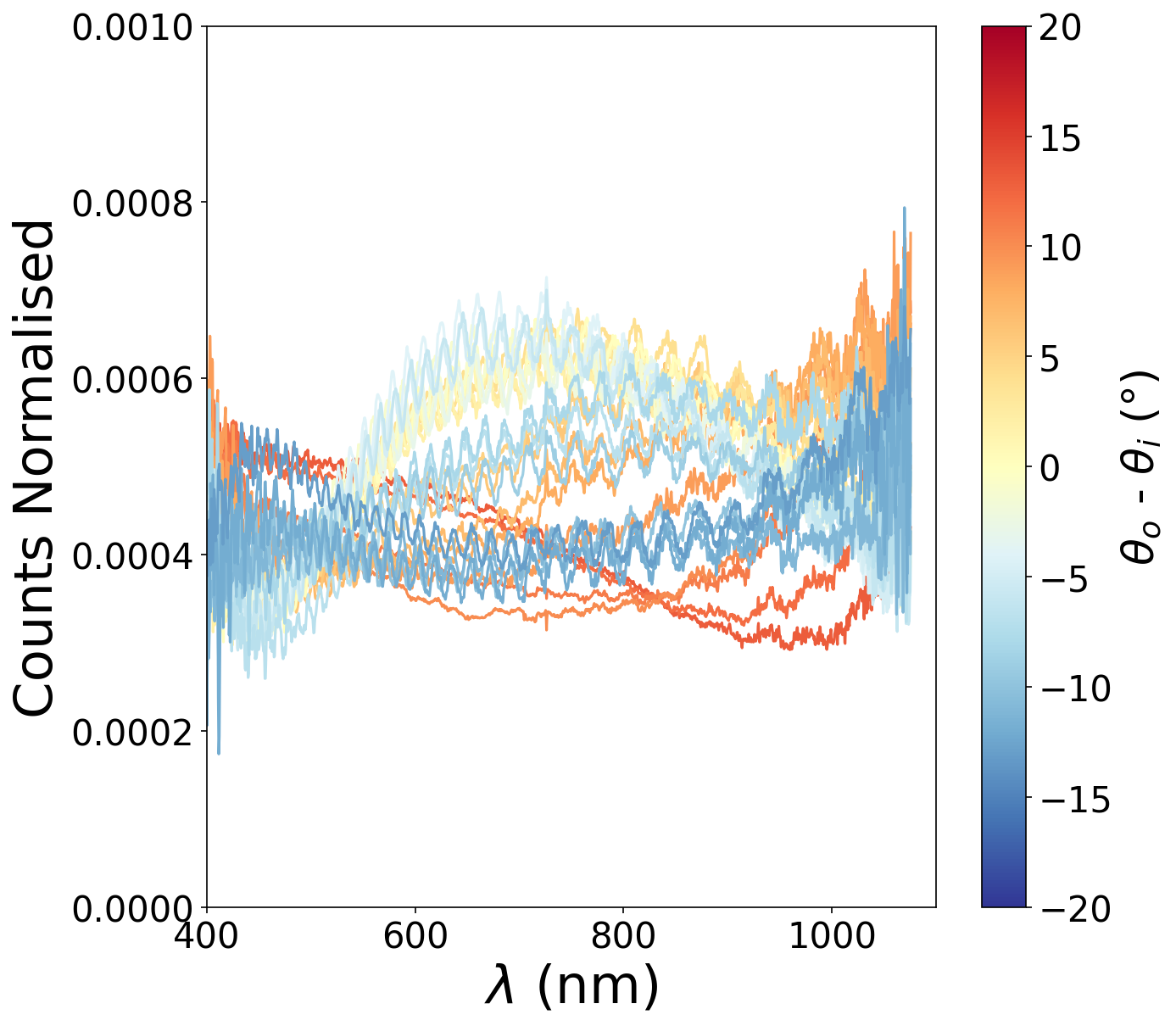}
        \caption{Spectral data with constant $\theta_i$.}
    \end{subfigure}
    \hfill
    \begin{subfigure}[b]{0.48\textwidth}
        \centering
        \includegraphics[height=60mm]{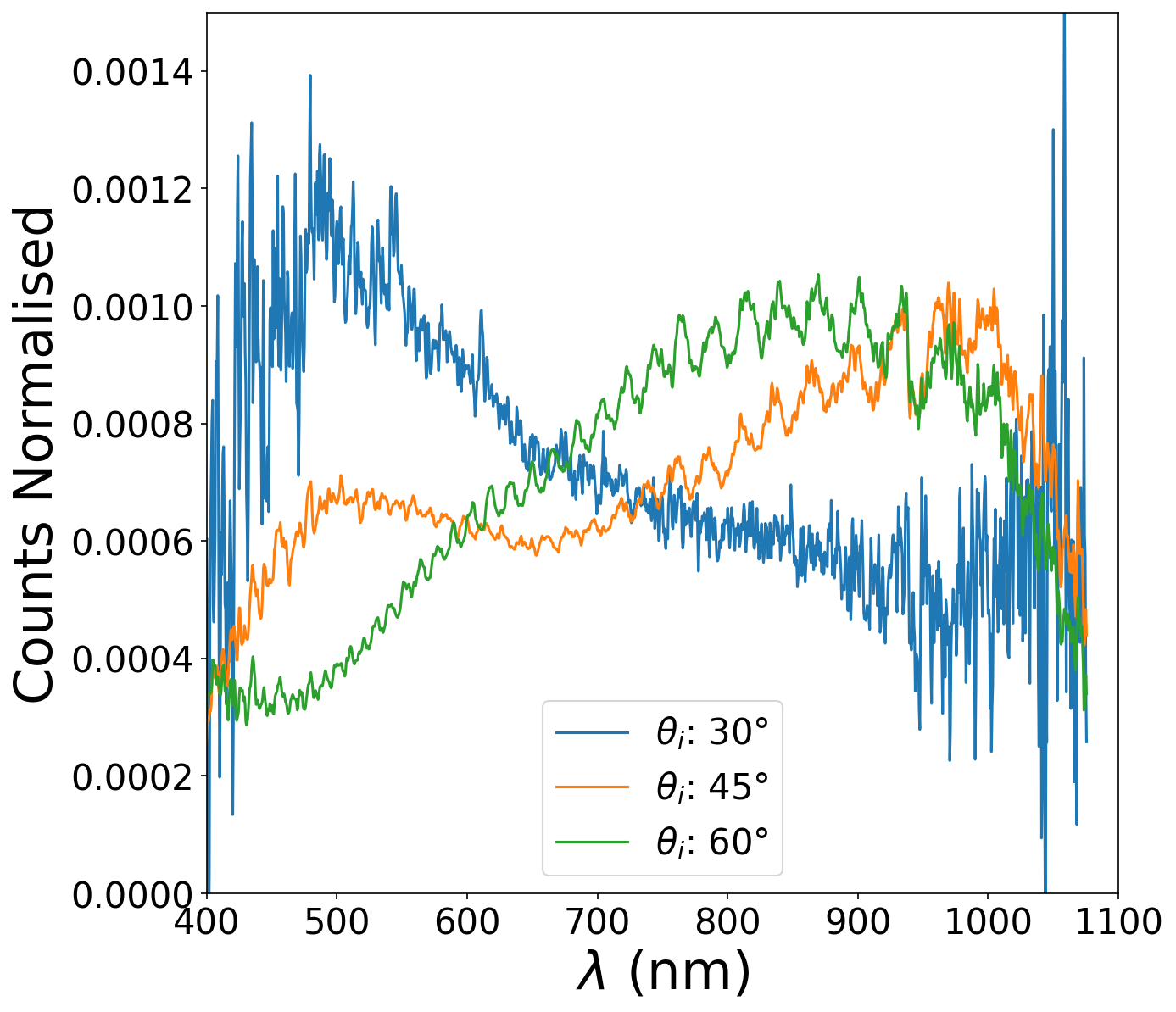}
        \caption{Spectral data with constant $\theta_o$.}
    \end{subfigure}
    \vspace{0.5cm}
    \begin{subfigure}[b]{0.9\textwidth}
        \centering
        \includegraphics[width=\textwidth]{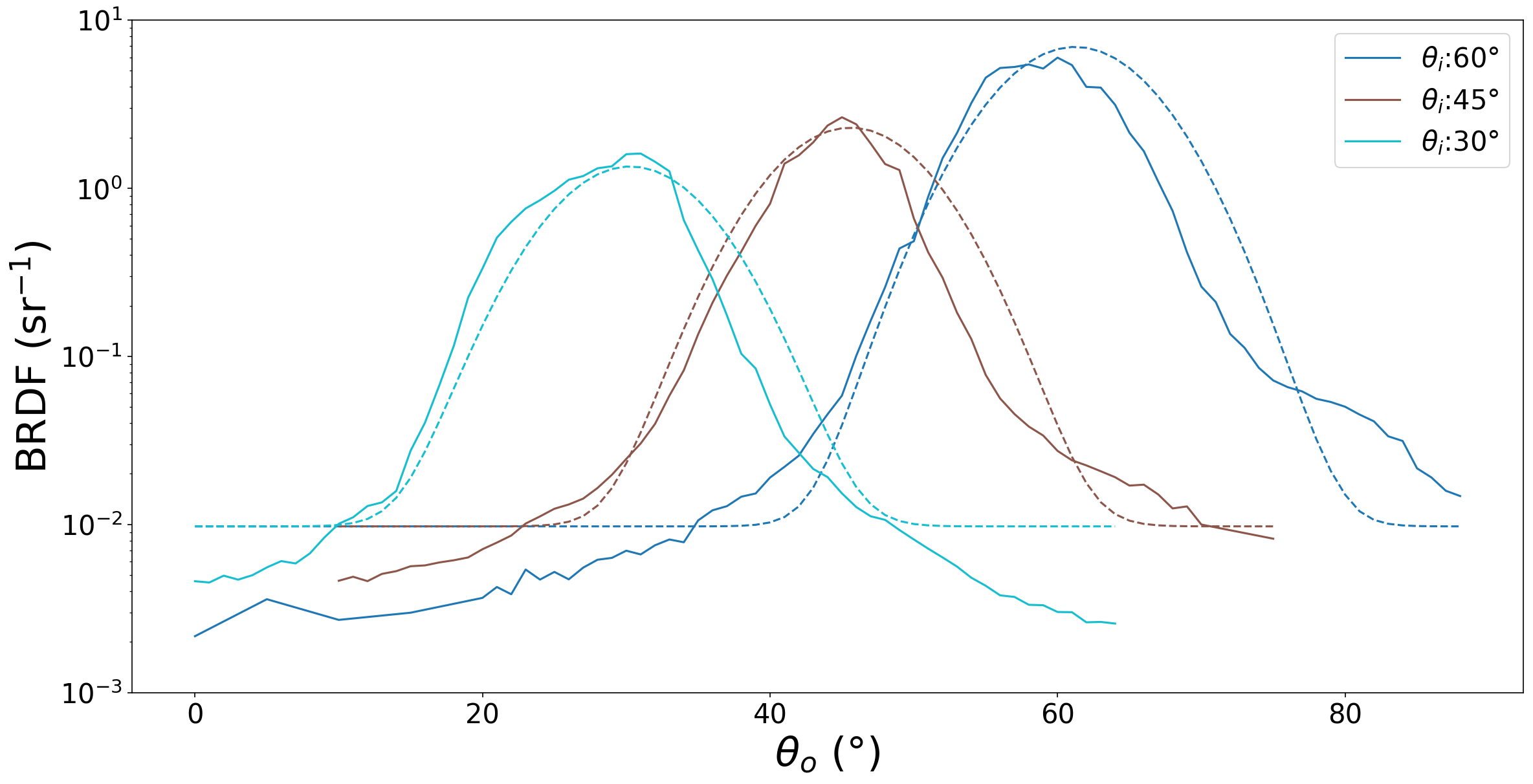}
        \caption{BRDF fit with RMSE = 0.093.}
    \end{subfigure}
    \\ \vspace{-0.5cm}
    \begin{subfigure}[b]{0.4\textwidth}
        \centering
        \includegraphics[width=\textwidth]{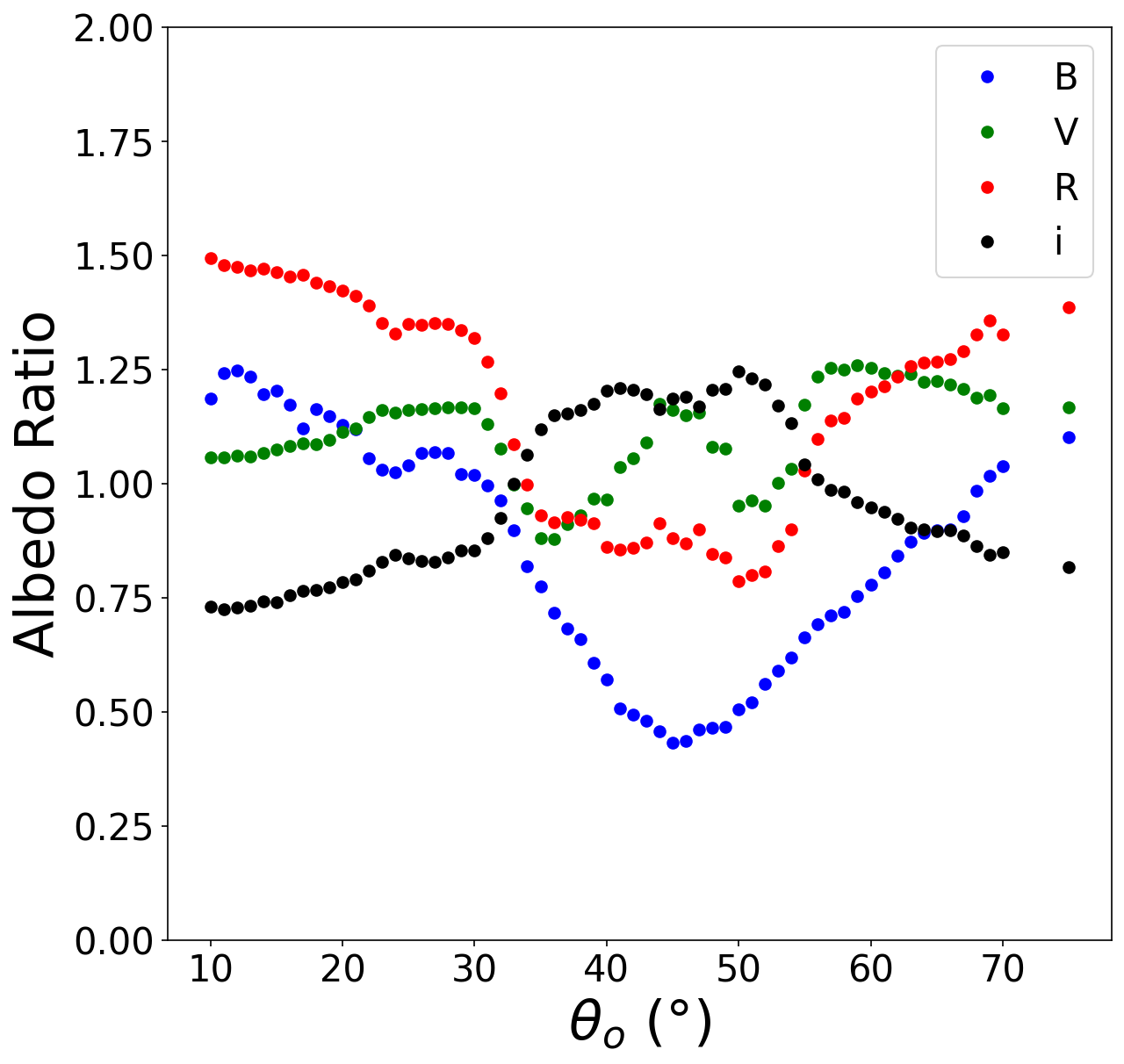}
        \caption{Albedo filter ratio determination with $\theta_i =$ 45$^\circ$.}
    \end{subfigure}
    \caption{Experimental results for the covered Solar Cell sample. (a) Spectral data for varying $\theta_o$ and $\theta_i$ = $30^\circ$. (b) Spectral data for constant $\theta_o$ = $62^\circ$ and varying $\theta_i$. (c) BRDF fit comparing measured (solid) and simulated (dashed) data. (d) Albedo filter ratio determination.}
\label{fig:SolarCell_Cover_Results}
\end{figure}


\clearpage

\section{Analysis}

The data uncertainty (10.2\% and 12.7$^\circ$) is significant. The BRDF uncertainty is dominated by the calibrator's unknown albedo, a constant error that the object’s albedo can compensate for. The angle uncertainty broadens specular peaks, which surface roughness in reflection models can compensate for. For these reasons, we find that it does not compromise the spectral data, which is the focus of the work. Still, possible wavelength-dependent systematic errors have not been independently quantified.


Table \ref{tab:Material_Properties_Espetrometro} shows that the albedo filter ratios are individual to each material, suggesting that they can bypass the albedo-area ambiguity and be used for material identification. The $B$ filter has the highest variation, showing that it carries the most information for material identification, even though it is the hardest filter to capture. Regarding the base parameters ($w, d, m$), they match the expected results, with the solar cells and CFRP having the lowest albedos, and the aluminium being the most specular.

The spectral measurements (graphs (a) and (b) of figures \ref{fig:Aluminium_Results} to \ref{fig:SolarCell_Cover_Results}) indicate that the reflectance response can depend both on $\theta_i$ and $\theta_o$ for some materials, contrary to the common assumption in previous studies \cite{LightCurveSimulatorDLR,TeseImagemRefletanciaMateriais}. Aluminium and CFRP spectra do remain unchanged across the tested geometries, whereas the solar cell shows a dependence primarily on $\theta_i$, and the MLI exhibits variations with both illumination and observing geometry. The spectral variations observed for the solar cell may be associated with the angle-dependent optical response of its constituent materials and surface layers
We hypothesise that MLI's different behaviour is caused by bulk versus layered materials. These results suggest that geometry-dependent effects should be considered when interpreting spectral observations and performing light-curve inversion for specific materials, and that high variations in specular peaks for specific filters can enable material identification.
For materials exhibiting geometry-dependent spectra, a consistent trend is observed where $w_B$ and $w_R$ decrease while $w_V$ and $w_i$ increase near the specular peak. Such effects introduce additional complexity into light-curve inversion and may explain discrepancies between observed and expected results. In particular, MLI displays a pronounced increase in infrared reflectance near the specular peak, providing a potentially useful diagnostic feature for material identification. Comparison of solar cells with and without cover glass further reveals that the cover glass produces an interference pattern in the spectral response. If detectable in spectral observations, this feature could enable discrimination between different solar cell designs and, in turn, satellite identification. Among the tested materials, CFRP most closely approximates Lambertian behaviour, exhibiting only a specular response at grazing geometries ($\theta_i ~\text{or}~ \theta_o > 70^\circ$), aligning with the literature \cite{CFRP_BRDF}.

The BRDF fitting results (graphs (c)) of figures \ref{fig:Aluminium_Results} to \ref{fig:SolarCell_Cover_Results})  show that the Cook–Torrance model provides an accurate representation of the measured reflectance behaviour for all investigated materials. However, noticeable deviations between the model and measurements emerge at grazing angles, which can be attributed both to limitations of the Cook–Torrance formulation and to experimental constraints of the measurement apparatus. In particular, at $\theta_i ~\text{or}~ \theta_o > 80^\circ$ , the incident/reflected beam is partially occluded by the experimental setup, leading to a decrease in the measurement value. Consequently, the fitted BRDF models should be used with caution in this angular regime. 




\section{Data Availability}

The prototype spectro-goniometer \emph{STL} files and the raw data measurements are available on the GitHub\footnote{https://github.com/LuisGoncalves1/BRDF\_CAD\_Spectrometer} page and on Zenodo \cite{Zenodo_Code}.

\section{Conclusions}
\label{sec:conclusion}

This study presented and analysed a spectral BRDF database for representative space materials relevant to resident space object characterisation, including aluminium, MLI, solar cells with or without cover glass, and CFRP, with the Cook-Torrance parameters and $B,V,R, i$ albedo filter ratios determined for each. This was done through the use of a 3D-printed spectrometer-goniometer which enables completion and verification by other research groups. 

The results highlight clear differences in reflectance behaviour among the tested materials. Aluminium and CFRP exhibit relatively stable spectral signatures with limited dependence on illumination and observation geometry. In contrast, layered materials like solar cells and MLI show pronounced variations in spectral response as a function of $\theta_i$ and $\theta_o$. These effects are primarily attributed to specular components, internal reflections, and wavelength-dependent transmission and interference phenomena within the layered structures. MLI demonstrated intermediate behaviour, with moderate angular dependence driven by its heterogeneous surface composition and multiple scattering between layers. Overall, the study confirms that spectral BRDF characteristics are material-dependent and that neglecting angular effects can lead to significant inaccuracies in photometric modelling for certain classes of space objects.

This work demonstrates the importance of incorporating full spectral and angular reflectance information into space object characterisation frameworks. The resulting database can help improve the fidelity of photometric inversion methods and support more robust identification and classification of space debris in future observational campaigns.

\section*{Acknowledgements}
    LPG acknowledges support from FCT – Fundação para a Ciência e a Tecnologia, I.P., Portugal through grant 2024.00506.BDANA and DOI identifier https://doi.org/10.54499/2024.00506.BDANA, from CFisUC UID/04564/2025 with DOI identifier 10.54499/UID/04564/2025 and from Fondazione Ing. Aldo Gini. BC acknowledges co-financing by the European Regional Development Fund (ERDF) through the Innovation and Digital Transition Thematic Programme (COMPETE 2030) under the project LOPES [project ID: COMPETE2030-FEDER-01185300]. DB acknowledges support from ENGAGE SKA (POCI-01-0145-FEDER-022217), funded by COMPETE 2020 and FCT, Portugal and from the HPC Chair - University of Évora. We acknowledge support from the European Regional Development Fund (FEDER) through the Innovation and Digital Transition Thematic Program (COMPETE 2030), of Portugal 2030, and by the European Union, Operation No. 14981 - COMPETE2030-FEDER-00860300 SPACE, and Operation No. 26198 - COMPETE2030-FEDER-03264900 ENFORCER. Manuscript presented at the International Astronautical Congress, IAC 2026 Antalya, Türkiye,  5–9 October 2026. Copyright by IAF.


\appendix

\bibliography{000_sample631}{}

\end{document}